\documentclass[aps,twocolumn,showpacs]{revtex4}
\usepackage{dcolumn}
\usepackage{float}
\usepackage{graphicx}
\usepackage{amsmath}
\usepackage{verbatim}
\usepackage{amssymb}
\usepackage{psfrag}
\usepackage{color}
\usepackage{bm}
\usepackage{wrapfig}
\usepackage{subfigure}
\usepackage{makeidx}
\usepackage{epsf}
\usepackage{multirow}
\usepackage{mathrsfs}
\usepackage{braket}
\usepackage{xcolor}
\let\SMintop\intop
\usepackage{esint}
\usepackage[colorlinks,linkcolor=blue,urlcolor=blue,citecolor=blue]{hyperref}
\usepackage{cleveref}

\crefalias{section}{appendix}
\crefname{appendix}{Appendix}{Appendices}
\Crefname{appendix}{Appendix}{Appendices}

\usepackage{etoolbox}
\begin{document}
\begingroup
	\title{Measurement Selects the Berry Connections in Non-Hermitian Wave-Packet Dynamics}
	
	\author{Tao Jiang$^{1}$}\thanks{These authors contributed equally to this work.}
	\author{Haiyang Yu$^{1}$}\thanks{These authors contributed equally to this work.}
	\author{Li-Chen Zhao$^{1,2,3}$}\email{zhaolichen3@nwu.edu.cn}
	\affiliation{$^{1}$School of Physics, Northwest University, Xi'an 710127, China}
	\affiliation{$^{2}$Shaanxi Key Laboratory for Theoretical Physics Frontiers, Xi'an 710127, China}
	\affiliation{$^{3}$NSFC-SPTP Peng Huanwu Center for Fundamental Theory, Xi'an 710127, China}
	\date{\today}
	\begin{abstract}
		Semiclassical transport in non-Hermitian systems lacks a consistent long-time description, and which Berry connections generates the observable effective magnetic field is unresolved. We derive variational equations of motion that remain quantitative over many driving periods and show that the connection is fixed by the measurement rather than by the Hamiltonian alone: the biorthogonal, right-state, and left-state definitions of the position expectation value each select their own connections and yield distinct trajectories for a single band structure. We find that the coupling between the momentum-space width and chirp plays a crucial role in wave-packet transport in non-Hermitian systems, affecting both the right- and left-state trajectories. Accounting for this coupling improves the accuracy of long-time trajectory predictions for wave packets of finite width.  Our theory with infinitely broad packets in real space reduces to the previous theoretical results. Direct numerical simulations confirm the predicted trajectories within all our numerically observed time windows.
	\end{abstract}
	\maketitle\endgroup
	
\emph{Introduction}---Semiclassical wave-packet dynamics turns abstract quantum geometry usually described by effective magnetic fields into quantitative predictions for transport~\cite{Littlejohn1986,Sundaram1999,Xiao2010,Gao2014,Ren2026,Gao2026}, and has become the standard design and interpretation tool for topological~\cite{Thouless1983,Ke2020,Citro2023,Yang2025}, photonic~\cite{Onoda2004,Wimmer2017,Gianfrate2020,Chen2023}, and cold-atom experiments~\cite{Jotzu2014,Aidelsburger2015,Cooper2019,Braun2024}. In Hermitian systems, the dynamics of wave packets is primarily governed by the occupied band structure and its unique effective magnetic field~\cite{Sundaram1999,Xiao2010}. In contrast, there are four distinctive effective magnetic fields of an identical band for non-Hermitian systems, characterized by the corresponding four Berry connections~\cite{Shen,Silberstein2020,Montag2026,Arkhipov2026,Zhang2023Chains,Hu2025,GongWang2010,ZhangGong2019}.
Which is physically real remains unresolved, partly due to that the existing semiclassical theories fail to capture the long-time wave packet dynamics in non-Hermitian systems~\cite{Silberstein2020,Hu2025}.

Here we develop a Lagrangian variational framework for wave packets in non-Hermitian systems to describe the full semiclassical equations, and give a different answer to the question of which connection is real. We find that the connection is fixed not by the Hamiltonian alone but by how the observable is measured. Each admissible definition of the operator expectation value corresponds to a distinct measurement prescription, and each prescription selects its own members of the four-connection family. In particular, we find that width--chirp coupling plays an important role in determining the wave packet's semiclassical trajectory, since the imaginary part of the spectrum reshapes the wave packet's profile. These envelope parameters do not enter the usual lower-order semiclassical equations for a spatially extended wave packet in a Hermitian band~\cite{Sundaram1999,Xiao2010}.  Our theory with infinitely broad packets reduces exactly to the existing central-momentum results \cite{Silberstein2020,Xu2017}. The applicable conditions for our theory and previous ones are also clarified clearly. We choose an explicit model to demonstrate our theory. Numerical simulations indicate that our theory is applicable over very long time in comparison with previous theory. Semiclassical dynamics thus becomes predictive even on long time scales relevant to non-Hermitian transport.

\begin{figure*}[t]
		\centering
		\includegraphics[width=17.5cm,height=7.3cm]{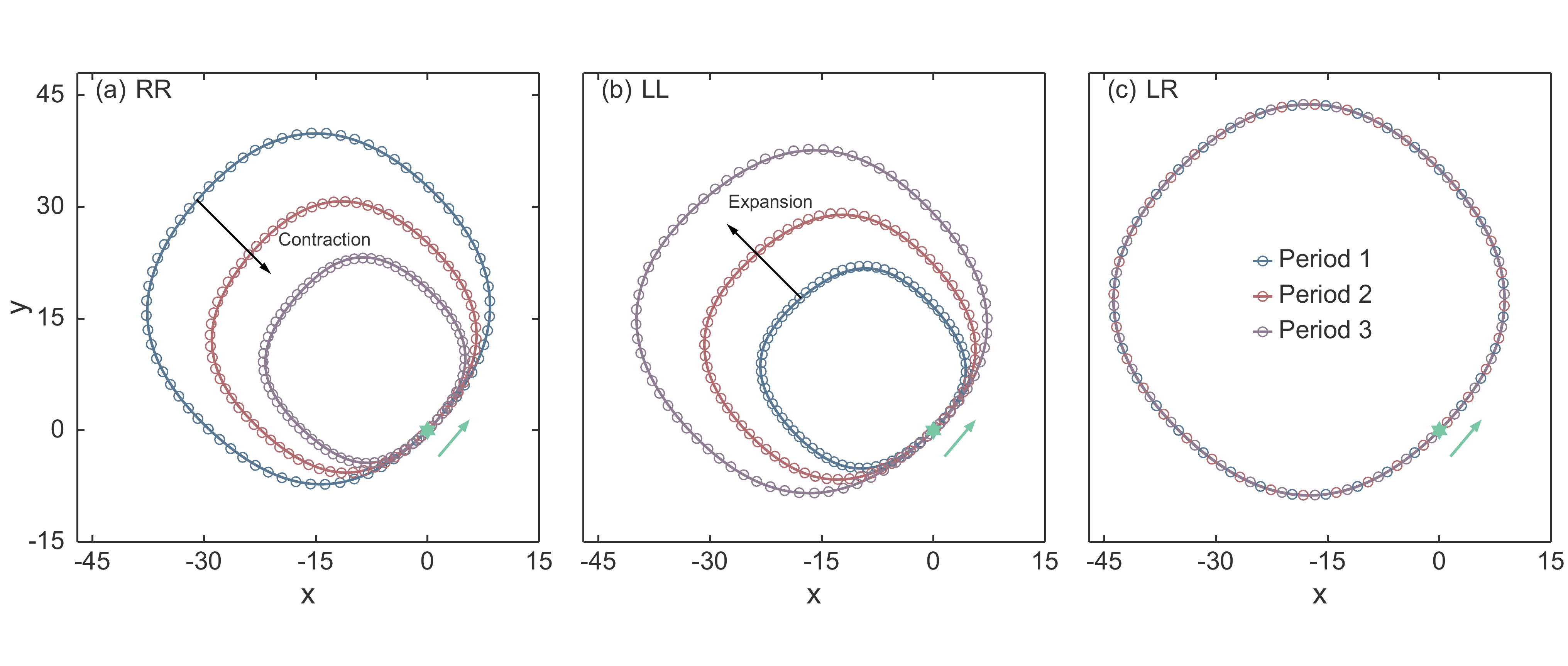}
		\caption{\label{1}Comparison between numerical and theoretical wave packet trajectories over three driving periods under a weak external force $F_0=0.025$, with the non-Hermitian parameter $\Omega_0=1$, an initial wave packet width $w^R(0)=0.05$ and $a^R(0)=1$ for the forward evolution of the right state (at $t=0$), and an initial wave packet width $w^L(0)=0.05$ and $a^L(0)=1$ for the backward evolution of the left state (at $\tau=0$). The trajectories are obtained using (a) $\bar{\boldsymbol{r}}_c^{RR}$, (b) $\bar{\boldsymbol{r}}_c^{LL}$ and (c) $\operatorname{Re}[\bar{\boldsymbol{r}}_c^{LR}]$. Open circles represent numerical results, while solid lines represent theoretical predictions. Blue, red, and purple indicate the first, second, and third periods, respectively. The green star marks the starting point, and the green arrows indicate the direction of motion (in the direction of increasing physical time $t$ in all panels). Black arrows indicate contraction in (a) and expansion in (b).}
\end{figure*}
\emph{Equations of Motion for Wave Packets in Non-Hermitian Systems}---
Many striking wave-packet dynamics were demonstrated in non-Hermitian systems, such as self-acceleration~\cite{Solnyshkov2021,LiWan2022}, wave-packet reshaping~\cite{Hu2023}, asymmetric transport~\cite{LiGong2020}, and abrupt wave-packet jumps~\cite{HeOzawa2026}. Of particular interest here is the influence of band geometry on wave-packet motion~\cite{Xu2017,Silberstein2020,Alon2024,Hu2025,Zhang2025Drift,ChenZhu2026}, which is typically reflected in semiclassical equations of motion. The geometry effects are usually described by Berry connections. But there are four different Berry connections for non-Hermitian systems ~\cite{Shen,Silberstein2020,Montag2026,Arkhipov2026,Zhang2023Chains,Hu2025,GongWang2010,ZhangGong2019}, in sharp contrast to the ones in Hermitian systems. As far as we know, the respective roles of these Berry connections remain unclear in wave-packet motion, partly because the existing semiclassical theories have difficulty describing the long-time dynamics of wave packets in non-Hermitian systems~\cite{Silberstein2020,Hu2025}.

The Lagrangian variational approach is commonly used to describe wave-packet motion ~\cite{Sundaram1999,Onoda2004,Culcer2005,Xiao2010,LiFu2006}.
But it was argued that the construction of a classical Lagrangian and the use of the Euler--Lagrange equations are no longer valid due to the nonconservation of energy and probability density~\cite{Silberstein2020}. Given the adjoint Hamiltonian and biorthonormal pairs required in the general variational formulation of non-Hermitian systems, we construct a real-valued Lagrangian density of the form
		\begin{eqnarray}\label{lagrangian0}
			{\small\begin{aligned}
				\mathscr{L}
				&= \frac{i}{2}\Bigl[\psi^{L\dagger}\partial_t\psi^R-(\partial_t\psi^{L\dagger})\psi^R
				+\psi^{R\dagger}\partial_t\psi^L-(\partial_t\psi^{R\dagger})\psi^L\Bigr]\\
				&\quad -\psi^{L\dagger}(H+V)\psi^R-\psi^{R\dagger}(H^\dagger+V)\psi^L.
			\end{aligned}}
		\end{eqnarray}
We set $\hbar=1$ and write the linear potential as $V(\bm r,t)=-\bm F(t)\cdot\bm r$. We assume that the force is sufficiently weak for interband transitions to be negligible. The trial wave packets can take various envelope forms. Here, we choose Gaussian envelopes as a representative example to demonstrate our results. The right and left trial wave functions are introduced in momentum space as
\begin{subequations}\label{eq:trial_states}
	\begin{eqnarray}
		|\widetilde{\psi}^{R}\rangle
		&\scriptstyle ={}&
		\scriptstyle a^{R}|\psi_{n}^{R}(\boldsymbol{k})\rangle e^{\left[\left(-\frac{1}{(w^{R})^{2}}+ib^{R}\right)\frac{|\boldsymbol{k}-\boldsymbol{k}_{c}^{R}|^{2}}{2}-i\boldsymbol{k}\cdot\boldsymbol{r}_{Gc}^{R}+i\theta^{R}\right]},
		\label{eq:trial_R}\\
		|\widetilde{\psi}^{L}\rangle
		&\scriptstyle ={}&
		\scriptstyle a^{L}|\psi_{n}^{L}(\boldsymbol{k})\rangle e^{\left[\left(-\frac{1}{(w^{L})^{2}}+ib^{L}\right)\frac{|\boldsymbol{k}-\boldsymbol{k}_{c}^{L}|^{2}}{2}-i\boldsymbol{k}\cdot\boldsymbol{r}_{Gc}^{L}+i\theta^{L}\right]},
		\label{eq:trial_L}
	\end{eqnarray}
\end{subequations}
where $|\psi _{n}^{R}(\boldsymbol{k})\rangle$ and $ |\psi _{n}^{L}(\boldsymbol{k})\rangle $ are given by $H(\boldsymbol{k})|\psi _{n}^{R}(\boldsymbol{k})\rangle =\varepsilon _n(\boldsymbol{k})|\psi _{n}^{R}(\boldsymbol{k})\rangle $ and $H^{\dagger}(\boldsymbol{k})|\psi _{n}^{L}(\boldsymbol{k})\rangle =\varepsilon _{n}^{*}(\boldsymbol{k})|\psi _{n}^{L}(\boldsymbol{k})\rangle $, within the single-band approximation. We set $\langle\psi_n^L|\psi_m^R\rangle=\delta_{nm}$ at each $\boldsymbol{k}$.
Six time-dependent variational parameters describe the envelope. Its amplitude, central momentum, and momentum-space width are denoted by $a^{s}$, $\boldsymbol{k}_c^{s}$, and $w^{s}$, respectively. The vector $\boldsymbol{r}_{Gc}^{s}$ denotes the real-space center of the Gaussian envelope, $b^{s}$ is the chirp parameter, and $\theta^{s}$ is the overall phase.  Here $s\in\{R,L\}$ labels the right ($R$) or left ($L$) state. The evolution equations for the variational parameters can be obtained from the Euler--Lagrange equations (See Sec.~I A in ~\cite{SM} for details). These parameters determine the Gaussian envelope at each time. Note that the mean position of the whole wave packet generally does not coincide with the center $\boldsymbol{r}_{Gc}^{s}$ of the Gaussian envelope in non-Hermitian systems (see Sec. I B in ~\cite{SM}), although they usually coincide with each other in Hermitian systems~\cite{Littlejohn1986,Sundaram1999,Xiao2010}. We further  derive the equations for these position expectation values based on the full wave functions, to compare with the center of mass motion measured in real  experiments or numerical simulations.

For an operator in non-Hermitian systems, there are four different forms for its expectation values \cite{Bergholtz2021,Fu2026,Wang2026}. Namely, $\langle\hat{O}\rangle_{lm}=\frac{\langle\Psi^{l}(t)|\hat{O}|\Psi^{m}(t)\rangle}{\langle\Psi^{l}(t)|\Psi^{m}(t)\rangle}$, with $l,m\in\{L,R\}$ labeling the bra and ket states, respectively. This brings that there are four Berry connections ($\bm{\mathcal{A}}^{RR}$, $\bm{\mathcal{A}}^{LL}$, $\bm{\mathcal{A}}^{LR}$, and $\bm{\mathcal{A}}^{RL}$) and each connection admits distinctive effective magnetic fields. There are also four expectation values for position and momentum, denoted by $\bar{\boldsymbol{r}}_c^{lm}(t)=\langle\hat{\boldsymbol{r}}\rangle_{lm}$ and $\bar{\boldsymbol{k}}_c^{lm}(t)=\langle\hat{\boldsymbol{k}}\rangle_{lm}$, respectively.
These provide many possibilities to systematically address the respective roles of the four Berry connections in wave-packet motion. Thus, we derive the evolution equations for these distinct position expectation values separately and explicitly.

For $\langle\hat{O}\rangle_{RR}$ measurement based on the states of the Hamiltonian $H(\boldsymbol{k})$, we obtain the mean position and momentum as
\begin{subequations}\label{eq:RR}
	\begin{align}
		\dot{\bar{\boldsymbol{k}}}_c^{RR}
		&= \boldsymbol{F}+(w^R)^2\operatorname{Im}
		\bigl\langle\nabla_{\boldsymbol{k}}\varepsilon_n
		-\boldsymbol{F}\times\boldsymbol{B}^{LR}\bigr\rangle_{LR}
		\notag\\
		&\quad +\bm{\mathcal{F}}^R
		(w^s,b^s,\boldsymbol{r}^s,\boldsymbol{k}^s),
		\label{eq:K_RR}\\[4pt]
		\dot{\bar{\boldsymbol{r}}}_c^{RR}
		&= \operatorname{Re}\!\Bigl[
		\bigl\langle\nabla_{\boldsymbol{k}}\varepsilon_n\bigr\rangle_{LR}
		-\bigl\langle\boldsymbol{F}\times
		\boldsymbol{B}^{LR}\bigr\rangle_{LR}
		\notag\\
		&\qquad {}-\bigl\langle
		(\boldsymbol{F}\cdot\nabla_{\boldsymbol{k}})
		\bm{\mathcal{A}}^{LR}
		\bigr\rangle_{LR}\Bigr]
		\notag\\
		&\quad +\tfrac{\mathrm{d}}{\mathrm{d}t}
		\bigl\langle\bm{\mathcal{A}}^{RR}\bigr\rangle_{RR}
		+\bm{\mathcal{Q}}^R
		(w^s,b^s,\boldsymbol{r}^s,\boldsymbol{k}^s).
		\label{eq:R_RR}
	\end{align}
\end{subequations}
$\bm{\mathcal{A}}^{lm}(\boldsymbol{k})=i\langle\psi_n^l(\boldsymbol{k})|\nabla_{\boldsymbol{k}}\psi_n^m(\boldsymbol{k})\rangle$ denotes the Berry connection of band $n$, with $l,m\in\{L,R\}$. The biorthogonal normalization $\langle\psi_n^L|\psi_n^R\rangle=1$ is maintained throughout, while $\langle\psi_n^R|\psi_n^R\rangle=1$ and $\langle\psi_n^L|\psi_n^L\rangle=1$ are additionally imposed when evaluating the $RR$ and $LL$ expectation values, respectively (See Sec.~I A in ~\cite{SM} for details). The Berry curvature $\boldsymbol{B}^{lm}=\nabla_{\boldsymbol{k}}\times\bm{\mathcal{A}}^{lm}$ acts as an effective magnetic field in the equations of motion. In the $\dot{\bar{\boldsymbol{k}}}_c^{RR}$ equation, the first term is the external force. The second term describes the momentum modification induced by the imaginary parts of the band dispersion and the anomalous velocity. The final term $\bm{\mathcal{F}}^{R}(w^s,b^s,\boldsymbol{r}^s,\boldsymbol{k}^s)$ collects the remaining corrections to the mean momentum associated with the evolution of the wave-packet width and chirp.  In the $\dot{\bar{\boldsymbol{r}}}_c^{RR}$ equation, the first term gives the group velocity from the momentum gradient of the band dispersion, and the second gives the anomalous velocity from the cross product of the applied force and the Berry curvature. The third term describes the velocity correction arising from the variation of the Berry connection $\bm{\mathcal{A}}^{LR}$ along the direction of the applied force in momentum space. The fourth term, the total time derivative of the mean Berry connection $\bm{\mathcal{A}}^{RR}$, gives another geometric correction. The final term $\bm{\mathcal{Q}}^{R}(w^s,b^s,\boldsymbol{r}^s,\boldsymbol{k}^s)$ collects the remaining corrections to center-of-mass velocity, induced by the evolution of the wave-packet width and chirp.  Both functions $\bm{\mathcal{Q}}^{R}(w^s,b^s,\boldsymbol{r}^s,\boldsymbol{k}^s)$ and $\bm{\mathcal{F}}^{R}(w^s,b^s,\boldsymbol{r}^s,\boldsymbol{k}^s)$  (their explicit expressions are given in Sec. I A of  \cite{SM}) incorporate contributions from the evolution of the wave-packet width and chirp, making the position expectation trajectories dependent on the properties of the wave-packet envelope. These envelope parameters do not appear in the usual lower-order semiclassical equations for a spatially extended wave packet in a Hermitian band~\cite{Littlejohn1986,Sundaram1999,Xiao2010}.

For $\langle\hat{O}\rangle_{LL}$ measurement based on the states of the Hamiltonian $H^{\dagger}(\boldsymbol{k})$, we obtain the mean position and momentum as
\begin{subequations}\label{eq:LL}
	\begin{align}
		\dot{\bar{\boldsymbol{k}}}_c^{LL}
		&= \boldsymbol{F}+(w^L)^2\operatorname{Im}
		\bigl\langle\nabla_{\boldsymbol{k}}\varepsilon_n^*
		-\boldsymbol{F}\times\boldsymbol{B}^{RL}\bigr\rangle_{RL}
		\notag\\
		&\quad +\bm{\mathcal{F}}^L
		(w^s,b^s,\boldsymbol{r}^s,\boldsymbol{k}^s),
		\label{eq:K_LL}\\[4pt]
		\dot{\bar{\boldsymbol{r}}}_c^{LL}
		&= \operatorname{Re}\!\Bigl[
		\bigl\langle\nabla_{\boldsymbol{k}}\varepsilon_n^*\bigr\rangle_{RL}
		-\bigl\langle\boldsymbol{F}\times
		\boldsymbol{B}^{RL}\bigr\rangle_{RL}
		\notag\\
		&\qquad {}-\bigl\langle
		(\boldsymbol{F}\cdot\nabla_{\boldsymbol{k}})
		\bm{\mathcal{A}}^{RL}
		\bigr\rangle_{RL}\Bigr]
		\notag\\
		&\quad +\tfrac{\mathrm{d}}{\mathrm{d}t}
		\bigl\langle\bm{\mathcal{A}}^{LL}\bigr\rangle_{LL}
		+\bm{\mathcal{Q}}^L
		(w^s,b^s,\boldsymbol{r}^s,\boldsymbol{k}^s).
		\label{eq:R_LL}
	\end{align}
\end{subequations}
The semi-classical equations within $\langle\hat{O}\rangle_{LL}$ and $\langle\hat{O}\rangle_{RR}$ observation  are similar in form, both containing contributions from band dispersion, geometric terms, and coupling terms involving the wave packet width and chirp. But their trajectories differ from each other significantly in their specific correction terms. In particular, at the initial time, when $w^R=w^L$ and the momentum centers coincide, the second terms on the right-hand sides of Eqs.~(\ref{eq:K_RR}) and (\ref{eq:K_LL}) are equal in magnitude and opposite in direction owing to the complex-conjugate relations between the corresponding band dispersions and Berry curvatures. The first three terms in the real-space trajectory equations, Eqs.~(\ref{eq:R_RR}) and (\ref{eq:R_LL}), are identical, but other terms are distinctive. As the momentum centers separate during evolution, the corresponding quantities are no longer necessarily related by complex conjugation, breaking the antisymmetry of the corrections and leading to distinct $\bar{\boldsymbol{r}}_c^{RR}$ and $\bar{\boldsymbol{r}}_c^{LL}$ trajectories. These differences are evident in the centroid trajectories shown in Figs.~\ref{1}(a) and (b).

For $\langle\hat{O}\rangle_{LR}$ or $\langle\hat{O}\rangle_{RL}$ measurement based on the states of both Hamiltonian $H(\boldsymbol{k})$ and Hamiltonian $H^{\dagger}(\boldsymbol{k})$,  the position and momentum expectation values are generally complex.  Since $\langle\hat{O}\rangle_{RL}=(\langle\hat{O}\rangle_{LR})^{*}$ for both operators,  the $\langle\hat{O}\rangle_{LR}$ and $\langle\hat{O}\rangle_{RL}$ measurements admit the same real parts.  We mainly focus on their real parts, $\operatorname{Re}[\bar{\boldsymbol{r}}_c^{LR}(t)]$ and $\operatorname{Re}[\bar{\boldsymbol{k}}_c^{LR}(t)]$, to describe the biorthogonal trajectories in spatial and momentum space, respectively. Thus we just show the ones for the $\langle\hat{O}\rangle_{LR}$ measurement, and the motion equations are given as
\begin{subequations}\label{eq:LR}
	\begin{align}
			\dot{\bar{\boldsymbol{k}}}_c^{LR}
			&= \boldsymbol{F},
			\label{eq:K_LR}\\[3pt]
			\dot{\bar{\boldsymbol{r}}}_c^{LR}
			&= \bigl\langle\nabla_{\boldsymbol{k}}\varepsilon_n\bigr\rangle_{LR}
			- \boldsymbol{F}\times\bigl\langle\boldsymbol{B}^{LR}\bigr\rangle_{LR}.
			\label{eq:R_LR}
	\end{align}
\end{subequations}
The applied force directly determines the momentum drift. In the position equation, the first term gives the group-velocity contribution, and the second gives the anomalous velocity associated with the biorthogonal Berry curvature $\boldsymbol{B}^{LR}$.  The forms are almost identical with the ones in Hermitian systems, just with replacing the usual Berry curvature by ones given by $\bm{\mathcal{A}}^{LR}$. The contributions from coupling between the wave-packet width and chirp are canceled perfectly, and the above concise forms are derived explicitly (see  Sec. I A in \cite{SM}).
	
	\begin{figure*}[t]
	\centering
	\includegraphics[width=17.5cm,height=5.3cm]{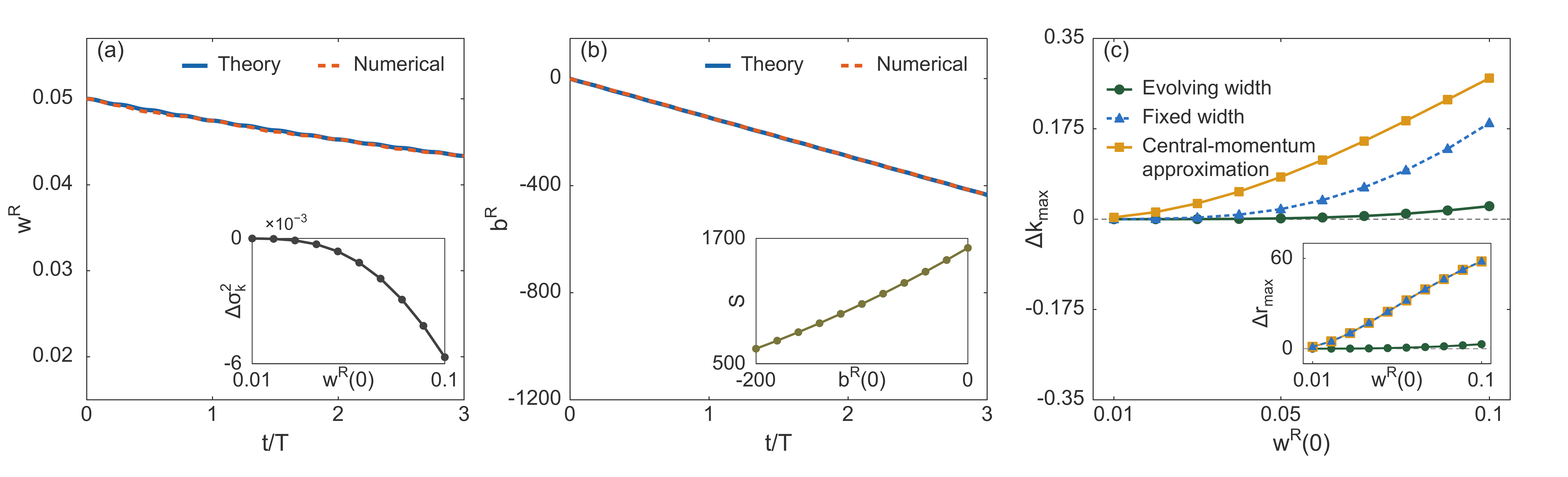}
	\caption{\label{2}(a) Comparison between the theoretical and numerical results for the time evolution of the momentum-space wave packet width $w^R$, where the blue solid line represents the theoretical prediction and the red dashed line represents the numerical result. The inset shows the difference between the final and initial momentum-space wave-packet variances after three driving periods, obtained from numerical simulations and plotted as a function of the initial width $w^R(0)$. The variance is defined as $\sigma_k^2=\left\langle|\bm{k}-\bm{k}_c^R|^2\right\rangle_{RR}$.  (b) Comparison between the theoretical and numerical results for the time evolution of the momentum-space chirp $b^R$ at a fixed initial wave packet width $w^R(0)=0.05$, where the blue solid line represents the theoretical prediction and the red dashed line represents the numerical result. The inset shows the area enclosed by the real-space trajectory over one driving period as a function of the initial chirp $b^R(0)$. (c) Comparison of the maximum deviations between theoretical and numerical trajectories in momentum space (main panel) and real space (inset) over three driving periods as a function of the initial momentum-space wave packet width $w^R(0)$. The green, blue, and orange curves correspond to the full theory including width evolution, the fixed-width theory, and the central-momentum approximation, respectively. }
\end{figure*}	
	
To test the above theoretical predictions, we numerically investigate wave-packet dynamics in a two-dimensional spin--orbit coupling model with gain and loss. Its momentum-space Hamiltonian is $H(\boldsymbol{k})=\frac{k_x^2+k_y^2}{2}\mathbb{I}+k_x\sigma_x+k_y\sigma_y+(\Omega+i\Omega_0)\sigma_z$, where $\mathbb{I}$ is the $2\times2$ identity matrix, $\sigma_x$, $\sigma_y$, and $\sigma_z$ are the Pauli matrices, $\Omega$ is a real parameter, and $\Omega_0$ sets the strength of gain and loss in the two components.
We consider the adiabatic evolution of a two-component right-state wave packet $\psi^R(\boldsymbol{r},t)=(\psi_1^R(\boldsymbol{r},t),\psi_2^R(\boldsymbol{r},t))^T$ under a weak external potential $V(\boldsymbol{r},t)$. We set the initial momentum-space centers to $\boldsymbol{k}_c^R(0)=\boldsymbol{k}_c^L(0)=(1,1)$ and choose a driving period of $T=8/F_0$. During each period, the potential sequentially takes the values $F_0x$, $F_0y$, $-F_0x$, and $-F_0y$, each lasting $T/4$, so that the net impulse over one period is zero.
We set $\Omega=-1$ to favor adiabatic following of the band with eigenvalue $\varepsilon_-(\boldsymbol{k})$~\cite{Nenciu,Muga,CPSun}, and take the initial chirp to be zero, $b^R(0)=0$. The initial real-space wave packets are obtained by applying the inverse Fourier transform to the momentum-space wave functions in Eq.~(\ref{eq:trial_R}) at $t=0$. All trajectories are plotted as displacements from their respective initial positions.

For the chosen parameters ensuring adiabatic evolution of the right-state, the corresponding left-state cannot  maintain adiabatic following during forward evolution, since the piecewise adiabatic regimes are inverse for them \cite{Nenciu,Muga,CPSun,Yu}. We therefore specify the left-state wave packet $\psi^L(\boldsymbol{r},t_{\mathrm f})$ in the selected band at the final time $t_{\mathrm f}$ and propagate it backward under the adjoint Hamiltonian. This procedure is equivalent to forward evolution under the auxiliary Hamiltonian $H_{\mathrm{aux}}(\tau)=-H^\dagger-V(\boldsymbol{r},t_{\mathrm f}-\tau)$, where $\tau=t_{\mathrm f}-t$, and favors adiabatic following of the same band by both states. The initial wave packet for the evolution under $H_{\mathrm{aux}}(\tau)$ at $\tau=0$ is obtained by applying the inverse Fourier transform to Eq.~(\ref{eq:trial_L}). These operations can solve the adiabatic problem of left-states, and give reasonable ones for the corresponding right-states. We then calculate the $\bar{\boldsymbol{r}}_c^{LR}$ and $\bar{\boldsymbol{r}}_c^{LL}$ based on right-states and their corresponding left-states at each moment (see Sec. I A in ~\cite{SM}).
Fig.~\ref{1} shows the real-space trajectories obtained from the position expectation values  $\bar{\boldsymbol{r}}_c^{RR}$, $\bar{\boldsymbol{r}}_c^{LL}$ and $Re[\bar{\boldsymbol{r}}_c^{LR}]$, respectively.  The  $\bar{\boldsymbol{r}}_c^{RR}$ contracts with each successive period [Fig.~\ref{1}(a)], while the  $\bar{\boldsymbol{r}}_c^{LL}$ expands [Fig.~\ref{1}(b)]. The trajectory $Re[\bar{\boldsymbol{r}}_c^{LR}]$ follows the same path in all three periods [Fig.~\ref{1}(c)].  Our theoretical predictions agree well with the numerical results within all our numerically observed time windows. The changes in the $\bar{\boldsymbol{r}}_c^{RR}$ and $\bar{\boldsymbol{r}}_c^{LL}$ from one period to the next one suggest that the width and chirp play important roles in the wave packet dynamics, which generally do not emerge in the semi-classical equations for Hermitian systems. Then we examine how the evolution of the wave-packet width and chirp affects the center-of-mass motion in non-Hermitian systems.

\emph{Effects of width--chirp coupling on semiclassical motion.}---The functions $\bm{\mathcal{Q}}^{R,L}(w^s,b^s,\boldsymbol{r}^s,\boldsymbol{k}^s)$ and $\bm{\mathcal{F}}^{R,L}(w^s,b^s,\boldsymbol{r}^s,\boldsymbol{k}^s)$ in the above equations of motion explicitly indicate that the coupling between chirp and width influences the motion of wave packets. Nevertheless, it is not easy to see clearly the contributions of these factors to wave-packet dynamics due to the complexity of their coupling. Thus, we investigate their evolution and examine how they modify wave-packet motion in detail, taking the $\bar{\boldsymbol{r}}_c^{RR}$ trajectory as an example.  The variational equations give the following evolution equations for the momentum-space width $w^R$ and chirp parameter $b^R$ of the right-state wave packet (see Sec. I A in ~\cite{SM}):
	\begin{align*}
		\dot{w}^R
		&= \frac{(w^R)^3}{4}\operatorname{Im}
		\left\langle \nabla_{\boldsymbol{k}}^2
		\bigl(\varepsilon_n-\boldsymbol{F}\cdot\bm{\mathcal{A}}^{LR}\bigr)
		\right\rangle_{LR},\\
		\dot{b}^R
		&= -\frac{1}{2}\operatorname{Re}
		\left\langle \nabla_{\boldsymbol{k}}^2
		\bigl(\varepsilon_n-\boldsymbol{F}\cdot\bm{\mathcal{A}}^{LR}\bigr)
		\right\rangle_{LR}.
	\end{align*}
The rate of change of the momentum-space width depends on the imaginary part of the $LR$-weighted average of the momentum-space Laplacian of the effective dispersion $\varepsilon_n(\boldsymbol{k})-\boldsymbol{F}(t)\cdot\bm{\mathcal{A}}^{LR}(\boldsymbol{k})$. The momentum-dependent imaginary part of the spectrum of non-Hermitian systems is the main reason for the width variation.  For the $\bar{\boldsymbol{r}}_c^{RR}$ in Fig.~\ref{1}(a), the main panel of Fig.~\ref{2}(a) shows that the momentum-space width $w^R$ decreases over time, in good agreement with the variational prediction. This narrowing in momentum space is accompanied by a broadening of the wave packet in real space. The inset shows the change in the profile variance (characterized by $\sigma_k^2=\left\langle|\bm{k}-\bm{k}_c^R|^2\right\rangle_{RR}$) over three driving periods for different initial widths. It is seen that the wave packet profiles change greatly during the motion process, in comparison with the invariable ones for the corresponding linear Hermitian system (See Fig. S2 (b) in ~\cite{SM}).
	
The evolution of the chirp is determined by the real part of the $LR$-weighted average of the momentum-space Laplacian of the effective dispersion. As shown in the main panel of Fig.~\ref{2}(b),  the chirp evolves to be large values even from the initial zero setting, perfectly agreeing with our variational theory. Our numerical simulations directly demonstrate that the $\bar{\boldsymbol{r}}_c^{RR}$ trajectory changes greatly as the initial chirp $b^R(0)$ is varied. The inset of Fig.~\ref{2}(b) quantifies this effect by showing the real-space area enclosed by the closed path over one period with varying initial chirps $b^R(0)$. In non-Hermitian systems, the effects of width--chirp coupling play essential roles in the semi-classical dynamics of wave packets ~\cite{Graefe2011}. In contrast, the center-of-mass trajectory remains unchanged with  varying $b^R(0)$ for the corresponding Hermitian model, although the chirp affects the wave packet profile evolution in real space (See Sec. II in ~\cite{SM} for details).


We would like to discuss the validity regimes of the above semi-classical theory including width--chirp coupling, associated with other possible theoretical descriptions.  We derive trajectory equations by assuming a time-independent wave-packet width (see Sec.~I\,C of Ref.~\cite{SM} for details), with both the width and chirp held fixed. Interestingly, another central-momentum approximation theory can be obtained with the wave packet momentum $\bm{k}$ being approximated by its central value $\bm{k}_c$ in the limit $w^R(0)\to0$, which exactly reduces to the previous semiclassical theory obtained by using the Schr\"{o}dinger equation directly  ~\cite{Silberstein2020,Xu2017} (See Sec. I D in ~\cite{SM} for details). These provide possibilities to check the validity regimes of these three distinct theoretical results.

Fig.~\ref{2}(c) compares the maximum deviations from the numerical trajectories over three driving periods as functions of $w^R(0)$. For $\bm u=\bm k$ or $\bm r$, we define $\Delta u_{\max}=\max_{0\le t\le 3T}|\bar{\bm u}_c^{RR}(t)-\bar{\bm u}_{c,\mathrm{num}}^{RR}(t)|$. The main panel shows $\Delta k_{\max}$ and the inset shows $\Delta r_{\max}$. For  extremely  small $w^R(0)$ (extremely wide width in real space), all three theories agree well with the numerical results. As $w^R(0)$ increases, the deviations of the central-momentum approximation and the fixed-width theory grow rapidly, whereas the full variational theory with taking the evolution of both the wave packet width and chirp, maintains strong applicabilities. This comparison demonstrates that incorporating the width--chirp coupling effects extends greatly the validity range of the semiclassical description, in comparison with the previous results ~\cite{Silberstein2020,Xu2017}. However, the variational predictions also begin to deviate from the numerical results for much larger $w^R(0)$ (narrower width in real space)  (see Sec.~III in ~\cite{SM} for details). These deviations arise primarily because wave packets that are initially too narrow in real space lose their Gaussian profiles during evolution, thereby invalidating the Gaussian ansatz used in our variational theory. These characters are similar to the conventional semiclassical wave-packet descriptions for Hermitian systems requiring spatially extended wave packets \cite{Sundaram1999,Xiao2010}.  These identify a suitable range of widths for valid semiclassical theory, and offer experimentally more accessible conditions for observing wave-packet dynamics in non-Hermitian systems.

	
\emph{Experimental proposal}---The above example model could be realized in ultracold atomic gases experiments, for which two-dimensional Raman-induced spin--orbit coupling has been realized ~\cite{Meng2016} and state-selective loss have been operated ~\cite{Ren2022}. We propose combining these techniques to simulate the two-dimensional non-Hermitian Hamiltonian studied here by introducing differential loss between the two effective spin states defined along the Zeeman-field axis. A Gaussian wave packet could be prepared in the selected band with a fixed initial central momentum and momentum-space width. Its initial chirp $b^R(0)$ could be tuned by varying the duration of free propagation before loading. A weak, spatially uniform force would then be applied successively along $+x$, $+y$, $-x$, and $-y$, each for a duration $T/4$. Following the in situ imaging approach used to measure center-of-mass motion in a dissipative atomic gas~\cite{Tao2026}, the $\bar{\boldsymbol{r}}_c^{RR}$ trajectory could be reconstructed from the center of mass of the normalized total density of the two components. To probe the other two trajectories, the paired left state could be prepared in a separate run by backward propagation under the adjoint Hamiltonian. Its normalized density would yield the $\bar{\boldsymbol{r}}_c^{LL}$ center of mass, while matter-wave interferometry~\cite{ValdesCuriel2021} could be adapted to reconstruct the complex amplitudes of the left and right states needed to evaluate  the $\operatorname{Re}[\bar{\boldsymbol{r}}_c^{LR}]$.
	
\emph{Conclusion and discussion.}---We have developed a variational framework for non-Hermitian wave-packet dynamics and derived semiclassical equations of motion for four definitions of the position expectation value. For a given band structure and external drive, the choice of position expectation value selects which Berry connections contribute to the geometric correction to the trajectory. Over the three driving periods studied here,  the $\operatorname{Re}[\bar{\boldsymbol{r}}_c^{LR}]$ repeats from one period to the next, while the $\bar{\boldsymbol{r}}_c^{RR}$ contracts and the $\bar{\boldsymbol{r}}_c^{LL}$ expands with each successive period. All three predictions agree with direct numerical simulations. In the $\bar{\boldsymbol{r}}_c^{RR}$ and $\bar{\boldsymbol{r}}_c^{LL}$ equations of motion, the momentum-space width and chirp are coupled and jointly influence the real-space center-of-mass motion. Taking the $\bar{\boldsymbol{r}}_c^{RR}$ trajectory as an example, we find that accounting for width--chirp coupling effects greatly extends the range of validity of semiclassical theory beyond that of previous theories~\cite{Silberstein2020,Xu2017}. These results offer experimentally more accessible conditions for observing wave-packet dynamics in non-Hermitian systems.
	
Our treatment assumes adiabatic evolution within a single band and describes the wave packet by an isotropic Gaussian envelope. For much narrower wave packets in real space, the accuracy of the variational prediction decreases as the envelope departs from a Gaussian profile during evolution. Extending the framework to anisotropic or non-Gaussian wave packets, as well as to wave packets whose components have independent envelopes, would allow us to test how the trajectories depend on the definition of the position expectation value in these settings. Near exceptional points, the description must also account for band mixing and nonadiabatic transitions. A further question is whether the imaginary parts of the band energies and their differences between bands can be used to estimate the time over which the semiclassical description remains accurate. Photonic lattices, cold atoms, and non-Hermitian metamaterials provide experimental platforms for testing these predictions.

	\emph{Acknowledgments}---
	This work is supported by the National Natural Science Foundation of China (Contracts No. 12375005, No. 12235007 and No. 12647102).

\onecolumngrid
\clearpage
\clearpage
\makeatletter
\patchcmd{\NAT@bibsetnum}{LastBibItem}{SM-LastBibItem}{}{}
\let\@bibsetup\NAT@bibsetnum
\let\intop\SMintop
\patchcmd{\endthebibliography}{LastBibItem}{SM-LastBibItem}{}{}
\let\set@firstnote\@gobble
\@booleanfalse\twocolumn@sw
\@booleantrue\raggedcolumn@sw
\raggedbottom
\let\title@column\title@column@default
\let\close@column\relax
\let\set@listindent\set@listindent@parshape
\let\@pacs\@empty
\let\@FMN@list\@empty
\patchcmd{\titleblock@produce}{FirstPage}{SM-FirstPage}{}{}
\makeatother
\setcounter{affil}{0}
\setcounter{page}{1}
\setcounter{section}{0}
\setcounter{figure}{0}
\setcounter{table}{0}
\setcounter{equation}{0}
\renewcommand{\thefigure}{S\arabic{figure}}
\renewcommand{\theequation}{S\arabic{equation}}
\renewcommand{\theHfigure}{SM.\arabic{figure}}
\renewcommand{\theHequation}{SM.\arabic{equation}}
\renewcommand{\theHsection}{SM.\arabic{section}}
\hypersetup{pageanchor=false}
\title{Supplemental Material for ``Measurement Selects the Berry Connection in Non-Hermitian Wave-Packet Dynamics''}
\author{Tao Jiang$^{1}$} 
\author{Haiyang Yu$^{1}$} 
\author{Li-Chen Zhao$^{1,2,3}$} 
\affiliation{$^{1}$School of Physics, Northwest University, Xi'an 710127, China}
\affiliation{$^{2}$Shaanxi Key Laboratory for Theoretical Physics Frontiers, Xi'an 710127, China}
\affiliation{$^{3}$NSFC-SPTP Peng Huanwu Center for Fundamental Theory, Xi'an 710127, China}
\date{\today}
\begin{abstract}
   We provide variational derivation processes for wave packet dynamics in non-Hermitian systems, including general forms with taking width-chirp coupling effects, the form with ignoring width variations, and their reduction to previous theoretical results with central-momentum approximations. The distinction between the Gaussian envelope center and the wave-packet centroid are shown directly. For comparison, long-time wave packet dynamics are demonstrated for the corresponding Hermitian systems.   The evolution of extremely broad and narrow wave packets are shown explicitly to demonstrate the limitations of our theoretical results.  
	\end{abstract}
\maketitle

\section{Variational Derivation of Wave Packet Dynamics in Non-Hermitian Systems}
\subsection{General Derivation}
We consider the adiabatic evolution of a wave packet in an arbitrary non-Hermitian system described by the Hamiltonian $H$, subject to a linear potential $V(\bm{r},t)=-\bm{F}(t)\cdot\bm{r}$. In the absence of the external potential, the momentum-space Hamiltonian is given by $H(\bm{k})$. The corresponding right and left eigenvalue equations are given by $H(\boldsymbol{k})|\psi_{n}^{R}(\boldsymbol{k})\rangle=\varepsilon_{n}|\psi_{n}^{R}(\boldsymbol{k})\rangle$ and $H^{\dagger}(\boldsymbol{k})|\psi_{n}^{L}(\boldsymbol{k})\rangle=\varepsilon_{n}^{*}|\psi_{n}^{L}(\boldsymbol{k})\rangle$, respectively, with the biorthonormality condition $\langle\psi_n^L(\boldsymbol{k})|\psi_m^R(\boldsymbol{k})\rangle=\delta_{nm}$.
Since the Hamiltonian is non-Hermitian, $H \neq H^\dagger$, we construct the Lagrangian density using both left and right states to simultaneously describe the Schr?dinger equations governed by $H$ and $H^\dagger$:
\begin{eqnarray}\label{SM-lagrangian}
		\begin{aligned}
			\mathscr{L}
			&=\frac{i}{2}\Bigl[
			\psi^{L\dagger}\partial_t\psi^R
			-(\partial_t\psi^{L\dagger})\psi^R
			+\psi^{R\dagger}\partial_t\psi^L
			-(\partial_t\psi^{R\dagger})\psi^L
			\Bigr]\\
			&\quad-\Bigl[
			\psi^{L\dagger}(H+V)\psi^R
			+\bigl[(H+V)\psi^R\bigr]^\dagger\psi^L
			\Bigr]\\
			&=2\mathrm{Re}\left[
			\frac{i}{2}\left(
			\psi^{L\dagger}\partial_t\psi^R
			-(\partial_t\psi^{L\dagger})\psi^R
			\right)
			-\psi^{L\dagger}(H+V)\psi^R
			\right].
	\end{aligned}
\end{eqnarray}
Correspondingly, we introduce trial wave functions for both the right and left states. We restrict the right-state trial wave packet to the $n$th band to describe its adiabatic evolution under $H$. Although the complex-conjugate relationship between the eigenvalues of $H$ and $H^\dagger$ means that the corresponding left state does not necessarily maintain adiabatic following~\cite{SM-Nenciu,SM-CPSun,SM-Dridi,SM-Muga}, we nevertheless constrain the left-state trial wave packet to the same band to maintain its biorthogonal pairing with the right-state ansatz. Taking Gaussian wave packets as an example, the trial wave functions are given by:
\begin{subequations}
	\begin{align}
		|\widetilde{\psi}^{R}\rangle
		&= a^R|\psi_n^R(\boldsymbol{k})\rangle
		e^{\left[\left(-\frac{1}{(w^R)^2}+ib^R\right)
			\frac{|\boldsymbol{k}-\boldsymbol{k}_c^R|^2}{2}
			-i\boldsymbol{k}\cdot\boldsymbol{r}_{Gc}^R+i\theta^R\right]},\label{SM-eqtrialR}\\
		|\widetilde{\psi}^{L}\rangle
		&= a^L|\psi_n^L(\boldsymbol{k})\rangle
		e^{\left[\left(-\frac{1}{(w^L)^2}+ib^L\right)
			\frac{|\boldsymbol{k}-\boldsymbol{k}_c^L|^2}{2}
			-i\boldsymbol{k}\cdot\boldsymbol{r}_{Gc}^L+i\theta^L\right]}.\label{SM-eqtrialL}
	\end{align}
\end{subequations}
Here, the Gaussian envelope is characterized by six time-dependent variational parameters: $a^s$, $\boldsymbol{k}_c^s$, $w^s$, $\boldsymbol{r}_{Gc}^s$, $b^s$, and $\theta^s$, representing its amplitude, central momentum, momentum-space width, real-space center, chirp, and overall phase, respectively, where $s\in\{R,L\}$ labels the right ($R$) or left ($L$) state.

Applying the Euler--Lagrange equations to the variational parameters yields the equations of motion for the right and left states. To simplify the notation, we introduce the Berry connections
\begin{equation}
	\bm{\mathcal{A}}^{lm}
	=i\langle\psi_n^l|
	\nabla_{\boldsymbol{k}}\psi_n^m\rangle,
	\qquad l,m\in\{L,R\},
\end{equation}
and the normalized Gaussian wave-packet-weighted expectation values
\begin{equation}
	\langle O\rangle_{lm}
	=\frac{
		\int\widetilde{\psi}^{l\dagger}
		O\widetilde{\psi}^m\,\mathrm{d}^2\boldsymbol{k}
	}{
		\int\widetilde{\psi}^{l\dagger}
		\widetilde{\psi}^m\,\mathrm{d}^2\boldsymbol{k}
	},
	\qquad l,m\in\{L,R\},
\end{equation}
with nonzero denominators. For the right state, the evolution equations for the parameters are given by:
{\small
	\begin{subequations}\label{SM-EqR}
		\begin{alignat}{2}
			\smash{\raisebox{\dimexpr 3ex-\height\relax}{$
					\left\{\vphantom{
						\begin{aligned}
							\frac{(w^{R})^{3}}{4}\\
							-\frac{1}{2}\\
							\frac{2\dot{w}^{R}}{w^{R}}\\
							\operatorname{Re}\left[\nabla_{\boldsymbol k}\varepsilon_n\right]\\
							\frac{2\dot{w}^{R}}{(w^{R})^{3}}\\
							\left(\frac{\dot{b}^{R}}{2}-i\frac{\dot{w}^{R}}{(w^{R})^{3}}\right)\\
							\operatorname{Re}\Biggl[\dot{\boldsymbol r}_{Gc}^{R}\\
							\left(\frac{\dot{b}^{R}}{2}-i\frac{\dot{w}^{R}}{(w^{R})^{3}}\right)\Biggr.
						\end{aligned}
					}\right.
					$}}\; &&
			\dot{w}^{R}
			&=\frac{(w^{R})^{3}}{4}\operatorname{Im}\left[
			\left\langle\nabla_{\boldsymbol k}^{2}
			\bigl(\varepsilon_n-\boldsymbol F\cdot\boldsymbol{\mathcal A}^{LR}\bigr)
			\right\rangle_{LR}\right],
			\label{SM-EqR:w}\\
			&&
			\dot{b}^{R}
			&=-\frac{1}{2}\operatorname{Re}\left[
			\left\langle\nabla_{\boldsymbol k}^{2}
			\bigl(\varepsilon_n-\boldsymbol F\cdot\boldsymbol{\mathcal A}^{LR}\bigr)
			\right\rangle_{LR}\right],
			\label{SM-EqR:b}\\
			&&
			\dot{\boldsymbol k}_{c}^{R}
			&=\boldsymbol F+(w^{R})^{2}\operatorname{Im}\left[\left\langle
			\nabla_{\boldsymbol k}\varepsilon_n
			-\boldsymbol F\times\boldsymbol B^{LR}
			-(\boldsymbol F\cdot\nabla_{\boldsymbol k})\boldsymbol{\mathcal A}^{LR}
			\right\rangle_{LR}\right]
			+(w^{R})^{2}\dot{b}^{R}\operatorname{Im}(\boldsymbol{\gamma}_2^{R})
			-\frac{2\dot{w}^{R}}{w^{R}}\operatorname{Re}(\boldsymbol{\gamma}_2^{R}),
			\label{SM-EqR:k}\\
			&&
			\dot{\boldsymbol r}_{Gc}^{R}
			&=\operatorname{Re}\left[\left\langle
			\nabla_{\boldsymbol k}\varepsilon_n
			-\boldsymbol F\times\boldsymbol B^{LR}
			-(\boldsymbol F\cdot\nabla_{\boldsymbol k})\boldsymbol{\mathcal A}^{LR}
			\right\rangle_{LR}\right]
			-b^{R}(w^{R})^{2}\operatorname{Im}\left[\left\langle
			\nabla_{\boldsymbol k}\varepsilon_n
			-\boldsymbol F\times\boldsymbol B^{LR}
			-(\boldsymbol F\cdot\nabla_{\boldsymbol k})\boldsymbol{\mathcal A}^{LR}
			\right\rangle_{LR}\right]\notag\\
			&&&
			\quad+\dot{b}^{R}\left[\operatorname{Re}(\boldsymbol{\gamma}_2^{R})
			-b^{R}(w^{R})^{2}\operatorname{Im}(\boldsymbol{\gamma}_2^{R})\right]
			+\frac{2\dot{w}^{R}}{(w^{R})^{3}}\left[
			b^{R}(w^{R})^{2}\operatorname{Re}(\boldsymbol{\gamma}_2^{R})
			+\operatorname{Im}(\boldsymbol{\gamma}_2^{R})\right],
			\label{SM-EqR:r}\\
			&&
			\frac{\dot{a}^{R}}{a^{R}}
			&=-\operatorname{Im}\left[
			\left\langle\boldsymbol F\cdot\boldsymbol{\mathcal A}^{LR}
			-\varepsilon_n\right\rangle_{LR}
			+\boldsymbol{\gamma}_2^{R}\cdot\left\langle
			\nabla_{\boldsymbol k}\varepsilon_n
			-\boldsymbol F\times\boldsymbol B^{LR}
			-(\boldsymbol F\cdot\nabla_{\boldsymbol k})\boldsymbol{\mathcal A}^{LR}
			\right\rangle_{LR}
			+\left(\frac{\dot{b}^{R}}{2}-i\frac{\dot{w}^{R}}{(w^{R})^{3}}\right)
			\left((\boldsymbol{\gamma}_2^{R})^{2}-\frac{2}{\gamma_1}\right)\right],
			\label{SM-EqR:A}\\
			&&
			\dot{\theta}^{R}
			&=\boldsymbol k_{c}^{R}\cdot\dot{\boldsymbol r}_{Gc}^{R}
			+\boldsymbol F\cdot\boldsymbol r_{Gc}^{R}
			+\operatorname{Re}\Biggl[
			\left\langle\boldsymbol F\cdot\boldsymbol{\mathcal A}^{LR}
			-\varepsilon_n\right\rangle_{LR}
			+\boldsymbol{\gamma}_2^{R}\cdot\left\langle
			\nabla_{\boldsymbol k}\varepsilon_n
			-\boldsymbol F\times\boldsymbol B^{LR}
			-(\boldsymbol F\cdot\nabla_{\boldsymbol k})\boldsymbol{\mathcal A}^{LR}
			\right\rangle_{LR}\notag\\
			&&&
			\quad+\left(\frac{\dot{b}^{R}}{2}-i\frac{\dot{w}^{R}}{(w^{R})^{3}}\right)
			\left((\boldsymbol{\gamma}_2^{R})^{2}-\frac{2}{\gamma_1}\right)\Biggr].
			\label{SM-EqR:theta}
		\end{alignat}
	\end{subequations}
}
where the quantities appearing in Eq.~\eqref{SM-EqR} are defined as
\begin{gather*}
		\gamma_1=(w^L)^{-2}+(w^R)^{-2}+i(b^L-b^R),
		\\[4pt]
		\boldsymbol{\gamma}_2^R
		=\langle\boldsymbol{k}\rangle_{LR}
		-\boldsymbol{k}_c^R.
\end{gather*}

Here, $\gamma_1$ denotes the complex inverse-width parameter of the
	overlap between the left and right Gaussian envelopes, while
	$\boldsymbol{\gamma}_2^R$ represents the offset of the biorthogonal
	momentum center relative to the right-state momentum center. This term couples the separation between the left and right wave-packet
	centers to wave-packet deformation, thereby affecting centroid transport.
Similarly, the evolution equations for the left-state parameters are given by:
{\small
	\begin{subequations}\label{SM-EqL}
		\begin{alignat}{2}
			\smash{\raisebox{\dimexpr 3ex-\height\relax}{$
					\left\{\vphantom{
						\begin{aligned}
							\frac{(w^{L})^{3}}{4}\\
							-\frac{1}{2}\\
							\frac{2\dot{w}^{L}}{w^{L}}\\
							\operatorname{Re}\left[\nabla_{\boldsymbol k}\varepsilon_n^{*}\right]\\
							\frac{2\dot{w}^{L}}{(w^{L})^{3}}\\
							\left(\frac{\dot{b}^{L}}{2}-i\frac{\dot{w}^{L}}{(w^{L})^{3}}\right)\\
							\operatorname{Re}\Biggl[\dot{\boldsymbol r}_{Gc}^{L}\\
							\left(\frac{\dot{b}^{L}}{2}-i\frac{\dot{w}^{L}}{(w^{L})^{3}}\right)\Biggr.
						\end{aligned}
					}\right.
					$}}\; &&
			\dot{w}^{L}
			&=\frac{(w^{L})^{3}}{4}\operatorname{Im}\left[
			\left\langle\nabla_{\boldsymbol k}^{2}
			\bigl(\varepsilon_n^{*}-\boldsymbol F\cdot\boldsymbol{\mathcal A}^{RL}\bigr)
			\right\rangle_{RL}\right],
			\label{SM-EqL:w}\\
			&&
			\dot{b}^{L}
			&=-\frac{1}{2}\operatorname{Re}\left[
			\left\langle\nabla_{\boldsymbol k}^{2}
			\bigl(\varepsilon_n^{*}-\boldsymbol F\cdot\boldsymbol{\mathcal A}^{RL}\bigr)
			\right\rangle_{RL}\right],
			\label{SM-EqL:b}\\
			&&
			\dot{\boldsymbol k}_{c}^{L}
			&=\boldsymbol F+(w^{L})^{2}\operatorname{Im}\left[\left\langle
			\nabla_{\boldsymbol k}\varepsilon_n^{*}
			-\boldsymbol F\times\boldsymbol B^{RL}
			-(\boldsymbol F\cdot\nabla_{\boldsymbol k})\boldsymbol{\mathcal A}^{RL}
			\right\rangle_{RL}\right]
			+(w^{L})^{2}\dot{b}^{L}\operatorname{Im}(\boldsymbol{\gamma}_2^{L})
			-\frac{2\dot{w}^{L}}{w^{L}}\operatorname{Re}(\boldsymbol{\gamma}_2^{L}),
			\label{SM-EqL:k}\\
			&&
			\dot{\boldsymbol r}_{Gc}^{L}
			&=\operatorname{Re}\left[\left\langle
			\nabla_{\boldsymbol k}\varepsilon_n^{*}
			-\boldsymbol F\times\boldsymbol B^{RL}
			-(\boldsymbol F\cdot\nabla_{\boldsymbol k})\boldsymbol{\mathcal A}^{RL}
			\right\rangle_{RL}\right]
			-b^{L}(w^{L})^{2}\operatorname{Im}\left[\left\langle
			\nabla_{\boldsymbol k}\varepsilon_n^{*}
			-\boldsymbol F\times\boldsymbol B^{RL}
			-(\boldsymbol F\cdot\nabla_{\boldsymbol k})\boldsymbol{\mathcal A}^{RL}
			\right\rangle_{RL}\right]\notag\\
			&&&
			\quad+\dot{b}^{L}\left[\operatorname{Re}(\boldsymbol{\gamma}_2^{L})
			-b^{L}(w^{L})^{2}\operatorname{Im}(\boldsymbol{\gamma}_2^{L})\right]
			+\frac{2\dot{w}^{L}}{(w^{L})^{3}}\left[
			b^{L}(w^{L})^{2}\operatorname{Re}(\boldsymbol{\gamma}_2^{L})
			+\operatorname{Im}(\boldsymbol{\gamma}_2^{L})\right],
			\label{SM-EqL:r}\\
			&&
			\frac{\dot{a}^{L}}{a^{L}}
			&=-\operatorname{Im}\left[
			\left\langle\boldsymbol F\cdot\boldsymbol{\mathcal A}^{RL}
			-\varepsilon_n^{*}\right\rangle_{RL}
			+\boldsymbol{\gamma}_2^{L}\cdot\left\langle
			\nabla_{\boldsymbol k}\varepsilon_n^{*}
			-\boldsymbol F\times\boldsymbol B^{RL}
			-(\boldsymbol F\cdot\nabla_{\boldsymbol k})\boldsymbol{\mathcal A}^{RL}
			\right\rangle_{RL}
			+\left(\frac{\dot{b}^{L}}{2}-i\frac{\dot{w}^{L}}{(w^{L})^{3}}\right)
			\left((\boldsymbol{\gamma}_2^{L})^{2}-\frac{2}{\gamma_1^{*}}\right)\right],
			\label{SM-EqL:A}\\
			&&
			\dot{\theta}^{L}
			&=\boldsymbol k_{c}^{L}\cdot\dot{\boldsymbol r}_{Gc}^{L}
			+\boldsymbol F\cdot\boldsymbol r_{Gc}^{L}
			+\operatorname{Re}\Biggl[
			\left\langle\boldsymbol F\cdot\boldsymbol{\mathcal A}^{RL}
			-\varepsilon_n^{*}\right\rangle_{RL}
			+\boldsymbol{\gamma}_2^{L}\cdot\left\langle
			\nabla_{\boldsymbol k}\varepsilon_n^{*}
			-\boldsymbol F\times\boldsymbol B^{RL}
			-(\boldsymbol F\cdot\nabla_{\boldsymbol k})\boldsymbol{\mathcal A}^{RL}
			\right\rangle_{RL}\notag\\
			&&&
			\quad+\left(\frac{\dot{b}^{L}}{2}-i\frac{\dot{w}^{L}}{(w^{L})^{3}}\right)
			\left((\boldsymbol{\gamma}_2^{L})^{2}-\frac{2}{\gamma_1^{*}}\right)\Biggr].
			\label{SM-EqL:theta}
		\end{alignat}
	\end{subequations}
}
where
\begin{gather*}
		\boldsymbol{\gamma}_2^L
		=\langle\boldsymbol{k}\rangle_{RL}
		-\boldsymbol{k}_c^L
		=\langle\boldsymbol{k}\rangle_{LR}^{*}
		-\boldsymbol{k}_c^L.
\end{gather*}

The parameter $\bm{r}_{Gc}^R$ describes the real-space center of the Gaussian envelope. However, the full wave packet described by Eq.~(\ref{SM-eqtrialR}) also contains a momentum-dependent internal eigenstate, which affects the real-space wave-packet profile upon Fourier transformation. Consequently, $\bm{r}_{Gc}^R$ generally differs from the real-space centroid position $\bm{r}_c^R$ of the full wave packet. This distinction will be discussed in detail in the next subsection.
This centroid position generally coincides with the mean position defined by the normalized right-state expectation value $\bar{\bm{r}}_c^{RR}=\langle\hat{\bm{r}}\rangle_{RR}$. In non-Hermitian systems, however, expectation values can be defined in multiple ways. The biorthogonal structure of non-Hermitian Hamiltonians also allows the left-right expectation value $\bar{\bm{r}}_c^{LR}=\langle\hat{\bm{r}}\rangle_{LR}$. Similarly, for the left-state wave packet, we can define $\bar{\bm{r}}_c^{LL}=\langle\hat{\bm{r}}\rangle_{LL}$ and $\bar{\bm{r}}_c^{RL}=\langle\hat{\bm{r}}\rangle_{RL}$. The corresponding mean momenta can be defined through four expectation values: $\bar{\bm{k}}_c^{RR}=\langle\bm{k}\rangle_{RR}$, $\bar{\bm{k}}_c^{LR}=\langle\bm{k}\rangle_{LR}$, $\bar{\bm{k}}_c^{LL}=\langle\bm{k}\rangle_{LL}$, and $\bar{\bm{k}}_c^{RL}=\langle\bm{k}\rangle_{RL}$. Based on these definitions, we derive the corresponding equations of motion for the mean positions and momenta:
\begin{subequations}
	\begin{align}
		\llap{%
			\raisebox{-1.7\baselineskip}[0pt][0pt]{%
				$\left\{\vphantom{
					\begin{array}{c}
						x\\[16pt]x\\[16pt]x
				\end{array}}\right.$%
			}\quad}
		\dot{\bar{\bm{k}}}_c^{RR}
		&=\dot{\bm k}_c^R,
		\label{SM-eq:KRR}\\
		\dot{\bar{\bm{r}}}_c^{RR}
		&=\dot{\bm r}_{Gc}^R
		+\frac{d}{dt}
		\left\langle\bm{\mathcal A}^{RR}\right\rangle_{RR}
		\label{SM-eq:RRR}\\
		&=\dot{\bm r}_{Gc}^R
		+\left\langle
		\left(\dot{\bm k}_c^R\cdot\nabla_{\bm k}\right)
		\bm{\mathcal A}^{RR}
		\right\rangle_{RR}
		+\frac{w^R\dot w^R}{2}
		\left\langle
		\nabla_{\bm k}^2\bm{\mathcal A}^{RR}
		\right\rangle_{RR}.
		\notag
	\end{align}
\end{subequations}
\begin{subequations}
	\begin{align}
		\llap{%
			\raisebox{-1.7\baselineskip}[0pt][0pt]{%
				$\left\{\vphantom{
					\begin{array}{c}
						x\\[16pt]x\\[16pt]x
				\end{array}}\right.$%
			}\quad}
		\dot{\bar{\bm{k}}}_c^{LL}
		&=\dot{\bm k}_c^L,
		\label{SM-eq:KLL}\\
		\dot{\bar{\bm{r}}}_c^{LL}
		&=\dot{\bm r}_{Gc}^L
		+\frac{d}{dt}
		\left\langle\bm{\mathcal A}^{LL}\right\rangle_{LL}
		\label{SM-eq:RLL}\\
		&=\dot{\bm r}_{Gc}^L
		+\left\langle
		\left(\dot{\bm k}_c^L\cdot\nabla_{\bm k}\right)
		\bm{\mathcal A}^{LL}
		\right\rangle_{LL}
		+\frac{w^L\dot w^L}{2}
		\left\langle
		\nabla_{\bm k}^2\bm{\mathcal A}^{LL}
		\right\rangle_{LL}.
		\notag
	\end{align}
\end{subequations}
\begin{subequations}
	\begin{align}
		\raisebox{-0.6\baselineskip}[0pt][0pt]{$\Bigg\{$}\quad
		\dot{\bar{\bm{k}}}_c^{LR}
		&=\boldsymbol{F},
		\label{SM-eqKLR}\\
		\dot{\bar{\bm{r}}}_c^{LR}
		&=\langle \nabla_{\boldsymbol{k}}\varepsilon_n \rangle_{LR}
		-\boldsymbol{F}\times\langle \boldsymbol{B}^{LR} \rangle_{LR}.
		\label{SM-eqRLR}
	\end{align}
\end{subequations}
\begin{subequations}
		\begin{align}
			\raisebox{-0.6\baselineskip}[0pt][0pt]{$\Bigg\{$}\quad
			\dot{\bar{\bm{k}}}_c^{RL}
			&=\boldsymbol{F},
			\label{SM-eqKRL}\\
			\dot{\bar{\bm{r}}}_c^{RL}
			&=\langle \nabla_{\boldsymbol{k}}\varepsilon_n^* \rangle_{RL}
			-\boldsymbol{F}\times\langle \boldsymbol{B}^{RL} \rangle_{RL}.
			\label{SM-eqRRL}
		\end{align}
\end{subequations}
When evaluating Eqs.~(\ref{SM-eq:KRR}) and (\ref{SM-eq:RRR}), we require $\langle\psi_n^R(\boldsymbol{k})|\psi_n^R(\boldsymbol{k})\rangle=1$ and rescale the left eigenstate using the biorthonormality condition, so that both right-state normalization and biorthonormality are satisfied. Similarly, when evaluating Eqs.~(\ref{SM-eq:KLL}) and (\ref{SM-eq:RLL}), we require $\langle\psi_n^L(\boldsymbol{k})|\psi_n^L(\boldsymbol{k})\rangle=1$ and rescale the right eigenstate to satisfy biorthonormality simultaneously. These rescalings affect only the normalization of the internal eigenstates, without changing the band or the eigendirections. The envelope coefficients are adjusted correspondingly to keep the full wave functions unchanged.

Eqs.~(\ref{SM-eq:KRR}), (\ref{SM-eq:RRR}), (\ref{SM-eq:KLL}), and (\ref{SM-eq:RLL}) can be rewritten in the following form, as presented in the main text:
\begin{subequations}\label{SM-eq:RR}
		\begin{align}
			\dot{\bar{\boldsymbol{k}}}_c^{RR}
			&= \boldsymbol{F}+(w^R)^2\operatorname{Im}
			\bigl\langle\nabla_{\boldsymbol{k}}\varepsilon_n
			-\boldsymbol{F}\times\boldsymbol{B}^{LR}\bigr\rangle_{LR}
			+\bm{\mathcal{F}}^R(w^s,b^s,\boldsymbol{r}^s,\boldsymbol{k}^s),
			\label{SM-eq:K_RR}\\
			\dot{\bar{\boldsymbol{r}}}_c^{RR}
			&= \operatorname{Re}
			\bigl\langle\nabla_{\boldsymbol{k}}\varepsilon_n
			-\bm F\times\bm B^{LR}-(\bm F\cdot\nabla_{\bm k})\bm{\mathcal A}^{LR}\bigr\rangle_{LR}
			+\tfrac{\mathrm{d}}{\mathrm{d}t}
			\bigl\langle\bm{\mathcal{A}}^{RR}\bigr\rangle_{RR}
			+\bm{\mathcal{Q}}^R(w^s,b^s,\boldsymbol{r}^s,\boldsymbol{k}^s),
			\label{SM-eq:R_RR}
		\end{align}
\end{subequations}

and
\begin{subequations}\label{SM-eq:LL}
	\begin{align}
		\dot{\bar{\boldsymbol{k}}}_c^{LL}
		&= \boldsymbol{F}+(w^L)^2\operatorname{Im}
		\bigl\langle\nabla_{\boldsymbol{k}}\varepsilon_n^*
		-\boldsymbol{F}\times\boldsymbol{B}^{RL}\bigr\rangle_{RL}
 +\bm{\mathcal{F}}^L(w^s,b^s,\boldsymbol{r}^s,\boldsymbol{k}^s),
		\label{SM-eq:K_LL}\\
		\dot{\bar{\boldsymbol{r}}}_c^{LL}
		&= \operatorname{Re}
		\bigl\langle\nabla_{\boldsymbol{k}}\varepsilon_n^*
		-\bm F\times\bm B^{RL}-(\bm F\cdot\nabla_{\bm k})\bm{\mathcal A}^{RL}\bigr\rangle_{RL}
 +\tfrac{\mathrm{d}}{\mathrm{d}t}
		\bigl\langle\bm{\mathcal{A}}^{LL}\bigr\rangle_{LL}
		+\bm{\mathcal{Q}}^L(w^s,b^s,\boldsymbol{r}^s,\boldsymbol{k}^s),
		\label{SM-eq:R_LL}
	\end{align}
\end{subequations}
where
\[
\bm{\mathcal F}^{R}(w^s,b^s,\bm r^s,\bm k^s)
= -(w^{R})^{2}\operatorname{Im}\!\left[
\left\langle(\bm F\cdot\nabla_{\bm k})\bm{\mathcal A}^{LR}
\right\rangle_{LR}\right]
+(w^{R})^{2}\dot b^{R}\operatorname{Im}(\bm{\gamma}_{2}^{R})
-\frac{2\dot w^{R}}{w^{R}}\operatorname{Re}(\bm{\gamma}_{2}^{R}),
\]
\[
\begin{aligned}
	\bm{\mathcal Q}^{R}(w^s,b^s,\bm r^s,\bm k^s)
	={}&-b^{R}(w^{R})^{2}\operatorname{Im}\!\left[
	\left\langle\nabla_{\bm k}\varepsilon_n-\bm F\times\bm B^{LR}
	-(\bm F\cdot\nabla_{\bm k})\bm{\mathcal A}^{LR}
	\right\rangle_{LR}\right]\\
	&+\dot b^{R}\!\left[
	\operatorname{Re}(\bm{\gamma}_{2}^{R})
	-b^{R}(w^{R})^{2}\operatorname{Im}(\bm{\gamma}_{2}^{R})\right]
	+\frac{2\dot w^{R}}{(w^{R})^{3}}\!\left[
	b^{R}(w^{R})^{2}\operatorname{Re}(\bm{\gamma}_{2}^{R})
	+\operatorname{Im}(\bm{\gamma}_{2}^{R})\right],
\end{aligned}
\]
\[
\bm{\mathcal F}^{L}(w^s,b^s,\bm r^s,\bm k^s)
= -(w^{L})^{2}\operatorname{Im}\!\left[
\left\langle(\bm F\cdot\nabla_{\bm k})\bm{\mathcal A}^{RL}
\right\rangle_{RL}\right]
+(w^{L})^{2}\dot b^{L}\operatorname{Im}(\bm{\gamma}_{2}^{L})
-\frac{2\dot w^{L}}{w^{L}}\operatorname{Re}(\bm{\gamma}_{2}^{L}),
\]
\[
\begin{aligned}
	\bm{\mathcal Q}^{L}(w^s,b^s,\bm r^s,\bm k^s)
	={}&-b^{L}(w^{L})^{2}\operatorname{Im}\!\left[
	\left\langle\nabla_{\bm k}\varepsilon_n^{*}-\bm F\times\bm B^{RL}
	-(\bm F\cdot\nabla_{\bm k})\bm{\mathcal A}^{RL}
	\right\rangle_{RL}\right]\\
	&+\dot b^{L}\!\left[
	\operatorname{Re}(\bm{\gamma}_{2}^{L})
	-b^{L}(w^{L})^{2}\operatorname{Im}(\bm{\gamma}_{2}^{L})\right]
	+\frac{2\dot w^{L}}{(w^{L})^{3}}\!\left[
	b^{L}(w^{L})^{2}\operatorname{Re}(\bm{\gamma}_{2}^{L})
	+\operatorname{Im}(\bm{\gamma}_{2}^{L})\right].
\end{aligned}
\]

The above equations can be verified through numerical simulations. It should be noted that the variational equations of motion involve both the right and left wave functions, and evaluating the $LL$ and $LR$ position expectation values also requires the time evolution of the left state. The right and left states satisfy $i\partial_t|\psi^R(t)\rangle=[H+V(\boldsymbol{r},t)]|\psi^R(t)\rangle$ and $i\partial_t|\psi^L(t)\rangle=[H^\dagger+V(\boldsymbol{r},t)]|\psi^L(t)\rangle$, respectively. In non-Hermitian dynamics, adiabatic following of the right state does not generally imply adiabatic following of the corresponding left state~\cite{SM-Nenciu,SM-Muga}. We therefore use a terminal-value prescription for the left state. Given the left-state wave packet $|\psi^L(t_{\mathrm f})\rangle$ at the terminal time $t_{\mathrm f}$, we evolve it backward to $t=0$. To implement this procedure, we introduce $\tau=t_{\mathrm f}-t$ and $|\chi(\tau)\rangle=|\psi^L(t_{\mathrm f}-\tau)\rangle$. The backward evolution from $t=t_{\mathrm f}$ to $t=0$ is then obtained by evolving $|\chi(\tau)\rangle$ from $\tau=0$ to $\tau=t_{\mathrm f}$, with the initial condition $|\chi(0)\rangle=|\psi^L(t_{\mathrm f})\rangle$, according to
\begin{equation}
	i\partial_\tau|\chi(\tau)\rangle
	=\left[-H^\dagger-V(\boldsymbol{r},t_{\mathrm f}-\tau)\right]
	|\chi(\tau)\rangle.
\end{equation}
This prescription reverses both the propagation direction and the temporal sequence of the external driving. For the band considered here, backward propagation makes the selected left eigenband the growing branch, which favors adiabatic following. The resulting left-state data are reordered in physical time $t=t_{\mathrm f}-\tau$ and paired with the right state at the same instant to evaluate the biorthogonal position expectation value. In particular, $|\chi(0)\rangle$ is paired with $|\psi^R(t_{\mathrm f})\rangle$, while $|\chi(t_{\mathrm f})\rangle=|\psi^L(0)\rangle$ is paired with $|\psi^R(0)\rangle$. In the numerical simulations, we specify the initial momentum-space right state at $t=0$ for forward propagation and the initial momentum-space left state at $\tau=0$ for backward propagation according to Eqs.~(\ref{SM-eqtrialR}) and (\ref{SM-eqtrialL}), respectively. The corresponding initial real-space wave packets are obtained by inverse Fourier transformation. The Gaussian envelopes of the initial right and left states need not have identical shapes. Provided that the wave packets are sufficiently broad in real space, different initial widths of the right and left states primarily affect their respective $RR$ and $LL$ expectation-value trajectories, with little influence on the accuracy of the theoretical predictions or on the $LR$ trajectory. For convenience in setting the initial conditions, however, we generally choose equal initial widths and amplitudes for the two states, i.e., $w^R(0)=w^L(t_{\mathrm f})$ and $a^R(0)=a^L(t_{\mathrm f})$, and normalize the internal eigenstates separately, such that $\langle\psi_n^R(\boldsymbol{k})|\psi_n^R(\boldsymbol{k})\rangle=1$ and $\langle\psi_n^L(\boldsymbol{k})|\psi_n^L(\boldsymbol{k})\rangle=1$.

For the theoretical calculation, the initial variational parameters are extracted from the numerical states $|\psi^R(0)\rangle$ and $|\psi^L(0)\rangle$, using the corresponding eigenstate normalization described above. Here, $|\psi^L(0)\rangle=|\chi(t_{\mathrm f})\rangle$ is the final state obtained from the numerical evolution in $\tau$. The coupled variational equations are then integrated forward in physical time.

\subsection{Distinction Between the Envelope Center and the Wave-Packet Centroid}
For the wave packet described by Eq.~(\ref{SM-eqtrialR}), the Fourier transform to real space yields:
\begin{equation}
	\label{SM-eq:centroid-fourier-transform}
	\begin{aligned}
		\psi^{R}(\boldsymbol{r})
		&=\frac{1}{2\pi}\int
		e^{i\boldsymbol{k}\cdot\boldsymbol{r}}\,
		\widetilde{\psi}^{R}\,d^{2}k=\frac{a^{R}}{2\pi}
		e^{i\boldsymbol{k}_c^{R}\cdot\boldsymbol{R}+i\theta^{R}}
		\int
		\left|\psi_n^{R}(\boldsymbol{k}_c^{R}+\boldsymbol{K})\right\rangle
		e^{-\alpha_k^{R}K^{2}/2}
		e^{i\boldsymbol{K}\cdot\boldsymbol{R}}\,d^{2}K,
	\end{aligned}
\end{equation}
where $\boldsymbol{K}=\boldsymbol{k}-\boldsymbol{k}_c^{R}$, $\boldsymbol{R}=\boldsymbol{r}-\boldsymbol{r}_{Gc}^{R}$ and $\alpha_k^{R}=\frac{1}{(w^{R})^{2}}-ib^{R}$.
When the Gaussian envelope is sufficiently narrow in momentum space,
we expand the internal eigenstate to first order about
$\boldsymbol{k}_c^{R}$,
\begin{equation}
	\label{SM-eq:centroid-eigenstate-expansion}
	\left|\psi_n^{R}(\boldsymbol{k}_c^{R}+\boldsymbol{K})\right\rangle
	\approx
	\left|\psi_n^{R}(\boldsymbol{k}_c^{R})\right\rangle
	+\left.
	\boldsymbol{K}\cdot\nabla_{\boldsymbol{k}}
	\left|\psi_n^{R}(\boldsymbol{k})\right\rangle
	\right|_{\boldsymbol{k}=\boldsymbol{k}_c^{R}}.
\end{equation}
Substituting Eq.~\eqref{SM-eq:centroid-eigenstate-expansion} into
Eq.~\eqref{SM-eq:centroid-fourier-transform}, the real-space wave packet then takes the form
\begin{equation}
	\label{SM-eq:centroid-real-space-packet}
	\begin{aligned}
		\psi^{R}(\boldsymbol{r})
		\approx{}&
		\frac{a^{R}}{\alpha_k^{R}}
		e^{-(\boldsymbol{r}-\boldsymbol{r}_{Gc}^{R})^{2}/(2\alpha_k^{R})}
		e^{i\boldsymbol{k}_c^{R}\cdot
			(\boldsymbol{r}-\boldsymbol{r}_{Gc}^{R})+i\theta^{R}}
		\left[
		\left|\psi_n^{R}(\boldsymbol{k}_c^{R})\right\rangle
		+i\frac{\boldsymbol{r}-\boldsymbol{r}_{Gc}^{R}}{\alpha_k^{R}}
		\cdot
		\left.
		\nabla_{\boldsymbol{k}}\left|\psi_n^{R}(\boldsymbol{k})\right\rangle
		\right|_{\boldsymbol{k}=\boldsymbol{k}_c^{R}}
		\right].
	\end{aligned}
\end{equation}
Taking the squared norm of the real-space wave packet and retaining
terms through first order in the eigenstate-gradient correction, we obtain
\begin{equation}
	\label{SM-eq:centroid-real-space-density}
	\left|\psi^{R}(\boldsymbol{r})\right|^{2}
	\approx
	\left|\frac{a^{R}}{\alpha_k^{R}}\right|^{2}
	e^{-\beta R^{2}}
	\left[
	1+2\beta\boldsymbol{R}\cdot
	\boldsymbol{\mathcal A}^{RR}(\boldsymbol{k}_c^{R})
	\right],
\end{equation}
where $\beta=\operatorname{Re}[1/\alpha_k^{R}]$.
Substituting Eq.~\eqref{SM-eq:centroid-real-space-density} into the
normalized position expectation value gives the real-space centroid,
\begin{equation}
	\label{SM-eq:centroid-position}
	\begin{aligned}
		\boldsymbol{r}_c^{R}
		&\equiv
		\frac{\displaystyle\int
			\boldsymbol{r}\,|\psi^{R}(\boldsymbol{r})|^{2}\,d^{2}r}
		{\displaystyle\int
			|\psi^{R}(\boldsymbol{r})|^{2}\,d^{2}r}\approx
		\boldsymbol{r}_{Gc}^{R}
		+2\beta
		\frac{\displaystyle\int
			\boldsymbol{R}
			\left[
			\boldsymbol{R}\cdot
			\boldsymbol{\mathcal A}^{RR}(\boldsymbol{k}_c^{R})
			\right]
			e^{-\beta R^{2}}\,d^{2}R}
		{\displaystyle\int e^{-\beta R^{2}}\,d^{2}R}=
		\boldsymbol{r}_{Gc}^{R}
		+\boldsymbol{\mathcal A}^{RR}(\boldsymbol{k}_c^{R}),
	\end{aligned}
\end{equation}
where the last equality follows from the Gaussian second moment,
$\frac{\displaystyle\int R_i R_j e^{-\beta R^{2}}\,d^{2}R}
	{\displaystyle\int e^{-\beta R^{2}}\,d^{2}R}
	=\frac{\delta_{ij}}{2\beta}.$

\begin{figure}[H]
	\centering
	\includegraphics[width=9cm,height=8.5cm]{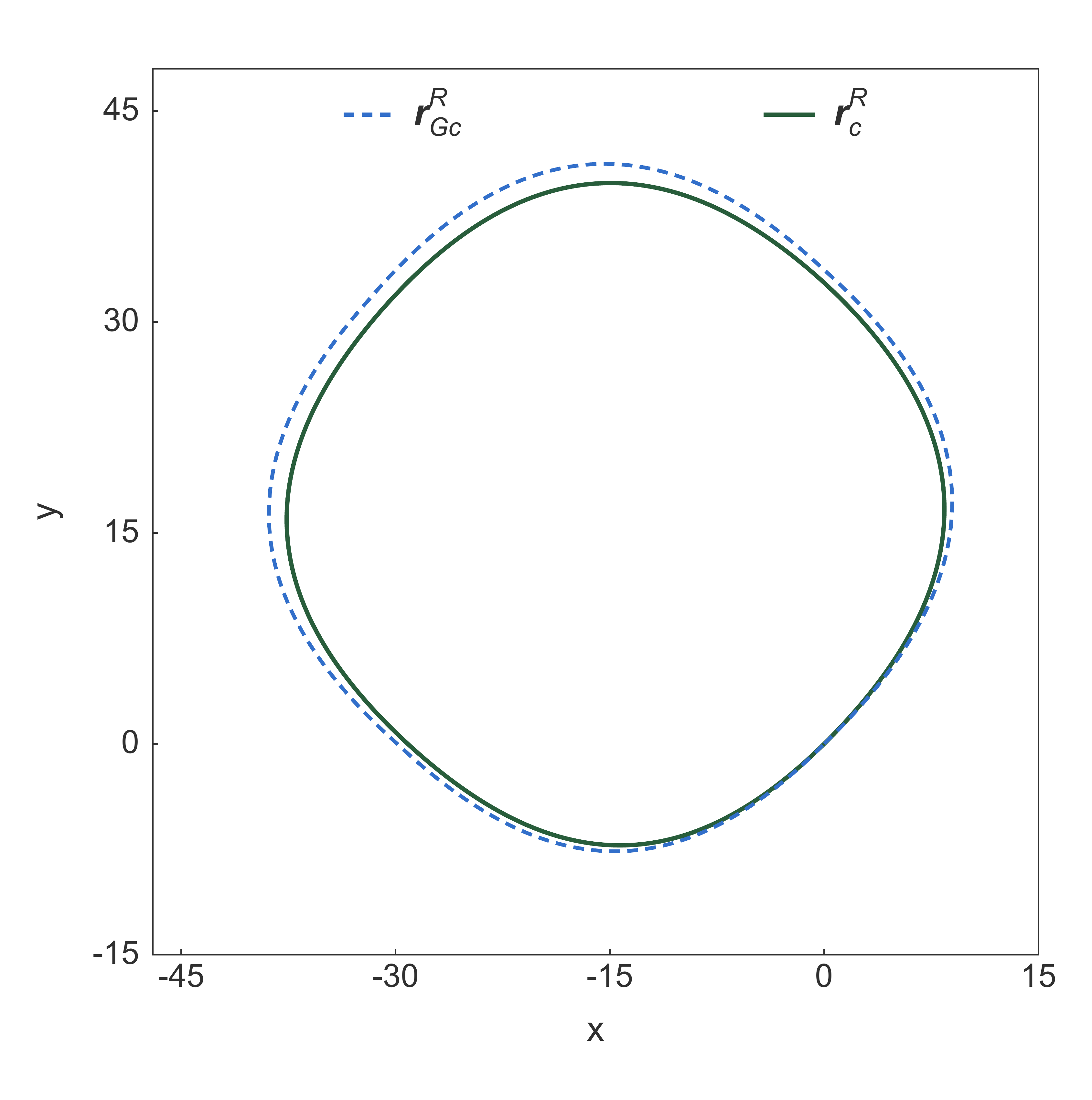}
	\caption{\label{SM-S1}Comparison between the theoretical trajectories of $\bm{r}_{Gc}^R$ and $\bm{r}_c^R$, highlighting their differences. The parameters are $F_0=0.025$ and the initial momentum-space wave packet width $w^R(0)=0.05$.}
\end{figure}

Taking a specific non-Hermitian two-level system as an example, we illustrate the differences between the theoretical trajectories of the Gaussian envelope center and the wave-packet centroid. Its momentum-space Hamiltonian is given by
\begin{equation}
	H(\boldsymbol{k})=
	\begin{pmatrix}
		\dfrac{k_x^2+k_y^2}{2}+\Omega+i\Omega_0 & k_x-ik_y\\
		k_x+ik_y & \dfrac{k_x^2+k_y^2}{2}-\Omega-i\Omega_0
	\end{pmatrix},\label{SM-Hk}
\end{equation}
where $\Omega$ is a real parameter and $\Omega_0$ sets the strength of gain and loss in the two components.
We consider the adiabatic evolution of a two-component right-state wave packet $\psi^R(\boldsymbol{r},t)=(\psi_1^R(\boldsymbol{r},t),\psi_2^R(\boldsymbol{r},t))^T$ under a weak external potential $V(\boldsymbol{r},t)=-\bm{F}\cdot \bm{r}$. During each driving period $T$, the potential takes the values $F_0x$, $F_0y$, $-F_0x$, and $-F_0y$ in succession, each for a duration $T/4$, giving zero net impulse over one period. We set $\Omega=-1$ to favor adiabatic following of the band with eigenvalue $\varepsilon_-(\boldsymbol{k})$. We set the initial chirp to zero, $b^R(0)=0$, and plot the displacements of the Gaussian envelope center and the full right-state wave-packet centroid relative to their respective initial positions, so that both trajectories start at the origin.
The differences between the theoretical trajectories of $\bm{r}_{Gc}^R$ and $\bm{r}_c^R$ are shown in Fig.~\ref{SM-S1}.

\subsection{Fixed-Width Approximation}	

In the variational description above, the momentum-space widths and chirps of the right and left wave packets evolve in time. Their contributions to the physical trajectories depend on the definition of the position expectation value. For comparison, we consider a fixed-envelope approximation in which $w^R$, $w^L$, $b^R$, and $b^L$ are held constant. The remaining variational parameters are the momentum centers, linear phase parameters, amplitudes, and overall phases.
In this approximation, the finite widths still modify the drift of the momentum centers. Together with the chirps, they also affect the evolution of the linear phase parameters $\boldsymbol{r}^R$ and $\boldsymbol{r}^L$.
The equations of motion for the right state are

{\small
	\begin{equation}\label{SM-EqRw}
		\left\{
		\begin{aligned}
			\dot{\boldsymbol k}_c^R
			&=\boldsymbol F+(w^R)^2\operatorname{Im}\left[
			\left\langle\nabla_{\boldsymbol k}
			\bigl(\varepsilon_n-\boldsymbol F\cdot\boldsymbol{\mathcal A}^{LR}\bigr)
			\right\rangle_{LR}\right],\\
			\dot{\boldsymbol r}_{Gc}^R
			&=\operatorname{Re}\left[
			\left\langle\nabla_{\boldsymbol k}
			\bigl(\varepsilon_n-\boldsymbol F\cdot\boldsymbol{\mathcal A}^{LR}\bigr)
			\right\rangle_{LR}\right]
			-b^R(w^R)^2\operatorname{Im}\left[
			\left\langle\nabla_{\boldsymbol k}
			\bigl(\varepsilon_n-\boldsymbol F\cdot\boldsymbol{\mathcal A}^{LR}\bigr)
			\right\rangle_{LR}\right],\\
			\frac{\dot a^R}{a^R}
			&=-\operatorname{Im}\left[
			\left\langle\boldsymbol F\cdot\boldsymbol{\mathcal A}^{LR}-\varepsilon_n
			\right\rangle_{LR}
			+\boldsymbol{\gamma}_2^R\cdot
			\left\langle\nabla_{\boldsymbol k}
			\bigl(\varepsilon_n-\boldsymbol F\cdot\boldsymbol{\mathcal A}^{LR}\bigr)
			\right\rangle_{LR}\right],\\
			\dot\theta^R
			&=\boldsymbol k_c^R\cdot\dot{\boldsymbol r}_{Gc}^R
			+\boldsymbol F\cdot\boldsymbol r_{Gc}^R
			+\operatorname{Re}\left[
			\left\langle\boldsymbol F\cdot\boldsymbol{\mathcal A}^{LR}-\varepsilon_n
			\right\rangle_{LR}
			+\boldsymbol{\gamma}_2^R\cdot
			\left\langle\nabla_{\boldsymbol k}
			\bigl(\varepsilon_n-\boldsymbol F\cdot\boldsymbol{\mathcal A}^{LR}\bigr)
			\right\rangle_{LR}\right],\\
			\dot{\bar{\boldsymbol r}}_c^{RR}
			&=\dot{\boldsymbol r}_{Gc}^R
			+\left\langle
			\bigl(\dot{\boldsymbol k}_c^R\cdot\nabla_{\boldsymbol k}\bigr)
			\boldsymbol{\mathcal A}^{RR}
			\right\rangle_{RR}.
		\end{aligned}
		\right.
	\end{equation}
}

The corresponding equations for the left state are

{\small
	\begin{equation}\label{SM-EqLw}
		\left\{
		\begin{aligned}
			\dot{\boldsymbol k}_c^L
			&=\boldsymbol F+(w^L)^2\operatorname{Im}\left[
			\left\langle\nabla_{\boldsymbol k}
			\bigl(\varepsilon_n-\boldsymbol F\cdot\boldsymbol{\mathcal A}^{LR}\bigr)
			\right\rangle_{LR}^{*}\right],\\
			\dot{\boldsymbol r}_{Gc}^L
			&=\operatorname{Re}\left[
			\left\langle\nabla_{\boldsymbol k}
			\bigl(\varepsilon_n-\boldsymbol F\cdot\boldsymbol{\mathcal A}^{LR}\bigr)
			\right\rangle_{LR}^{*}\right]
			-b^L(w^L)^2\operatorname{Im}\left[
			\left\langle\nabla_{\boldsymbol k}
			\bigl(\varepsilon_n-\boldsymbol F\cdot\boldsymbol{\mathcal A}^{LR}\bigr)
			\right\rangle_{LR}^{*}\right],\\
			\frac{\dot a^L}{a^L}
			&=-\operatorname{Im}\left[
			\left\langle
			\boldsymbol F\cdot(\boldsymbol{\mathcal A}^{LR})^{*}
			-\varepsilon_n^{*}
			\right\rangle_{RL}
			+\boldsymbol{\gamma}_2^L\cdot
			\left\langle\nabla_{\boldsymbol k}
			\bigl(\varepsilon_n-\boldsymbol F\cdot\boldsymbol{\mathcal A}^{LR}\bigr)
			\right\rangle_{LR}^{*}\right],\\
			\dot\theta^L
			&=\boldsymbol k_c^L\cdot\dot{\boldsymbol r}_{Gc}^L
			+\boldsymbol F\cdot\boldsymbol r_{Gc}^L
			+\operatorname{Re}\left[
			\left\langle
			\boldsymbol F\cdot(\boldsymbol{\mathcal A}^{LR})^{*}
			-\varepsilon_n^{*}
			\right\rangle_{RL}
			+\boldsymbol{\gamma}_2^L\cdot
			\left\langle\nabla_{\boldsymbol k}
			\bigl(\varepsilon_n-\boldsymbol F\cdot\boldsymbol{\mathcal A}^{LR}\bigr)
			\right\rangle_{LR}^{*}\right],\\
			\dot{\bar{\boldsymbol r}}_c^{LL}
			&=\dot{\boldsymbol r}_{Gc}^L
			+\left\langle
			\bigl(\dot{\boldsymbol k}_c^L\cdot\nabla_{\boldsymbol k}\bigr)
			\boldsymbol{\mathcal A}^{LL}
			\right\rangle_{LL}.
		\end{aligned}
		\right.
	\end{equation}
}

\subsection{Central-Momentum Approximation}	
Furthermore, neglecting chirp effects by taking $b^R,b^L,\dot{b}^R,\dot{b}^L\to0$, and considering the limit of infinitely broad wave packets in real space, corresponding to $w^R,w^L\to0$ in momentum space, we further assume that the left and right momentum centers and the complex overlap center $\boldsymbol{\mu}$ converge to the same momentum $\boldsymbol{k}_c$, with the band dispersion and Berry connections remaining smooth near $\boldsymbol{k}_c$. Under these conditions, we obtain:
\begin{equation}
	\langle f\rangle_{LR}\to f(\boldsymbol{k}_c),\qquad
	\boldsymbol{\gamma}_2^{R,L}\to0,\qquad \gamma_1^{-1}\to0.
\end{equation}
Let $h=\varepsilon_n-\boldsymbol{F}\cdot\bm{\mathcal{A}}^{LR}$. The right-state coefficient therefore approaches $\nabla_{\boldsymbol{k}}h$ in both descriptions, and the left-state coefficient approaches its complex conjugate. The finite-width correction to the momentum drift and the chirp-dependent correction to the linear phase dynamics both scale with the corresponding squared width and thus vanish. Both descriptions give
\begin{equation}
	\dot{\boldsymbol{k}}_c=\boldsymbol{F},\qquad
	\dot{\boldsymbol{r}}_{Gc}^R=\dot{\boldsymbol{r}}_{Gc}^L
	=\operatorname{Re}\!\left(\nabla_{\boldsymbol{k}}h\right).
\end{equation}
For the normalized biorthogonal position expectation value, the centroid velocity is
\begin{equation}
	\dot{\bar{\boldsymbol{r}}}_c^{LR}
	=\nabla_{\boldsymbol{k}}\varepsilon_n
	-\boldsymbol{F}\times\boldsymbol{B}^{LR}.
\end{equation}
For the normalized right-state position expectation value, both descriptions yield
\begin{eqnarray}
	\dot{\bar{\boldsymbol{r}}}_c^{RR}
	&=&\nabla_{\bm{k}}\left[
	\mathrm{Re}(\varepsilon_n(\bm{k}))
	+\bm{F}\cdot\mathrm{Re}\left(
	\bm{\mathcal{A}}^{RR}-\bm{\mathcal{A}}^{LR}
	\right)
	\right]\nonumber \\
	& &-\bm{F}\times\mathrm{Re}\left(
	\bm{B}^{RR}
	\right).\label{SM-rth1}
\end{eqnarray}
All momentum-dependent quantities in these limiting equations are evaluated at $\boldsymbol{k}_c(t)$. These results agree with the semiclassical equations of motion derived within the central-momentum approximation in Refs.~\cite{SM-Silberstein2020,SM-Xu2017}.

\section{Long-Time Wave Packet Dynamics in Hermitian Systems}
\begin{figure}[H]
	\centering
	\includegraphics[width=16.5cm,height=4.6cm]{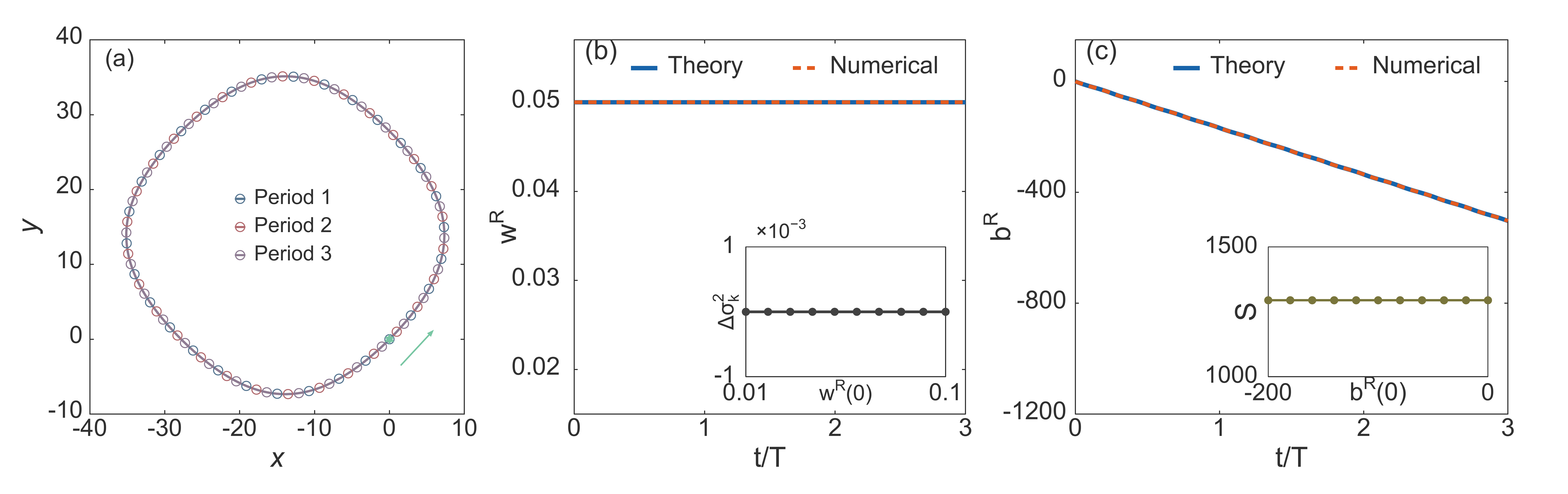}
	\caption{\label{SM-S2}(a) Comparison between numerical and theoretical wave packet trajectories over three driving periods. Open circles represent numerical results, while solid lines represent theoretical predictions. Blue, red, and purple correspond to the first, second, and third driving periods. (b) Comparison between the theoretical and numerical results for the time evolution of the momentum-space wave packet width $w^R$, where the blue solid line represents the theoretical prediction and the red dashed line represents the numerical result. The inset shows the difference between the final and initial momentum-space wave packet variances obtained from numerical simulations after three driving periods, as a function of the initial width $w^R(0)$. (c) Comparison between the theoretical and numerical results for the time evolution of the momentum-space chirp $b^R$ at a fixed initial wave packet width $w^R(0)=0.05$, where the blue solid line represents the theoretical prediction and the red dashed line represents the numerical result. The inset shows the area enclosed by the real-space trajectory over one driving period as a function of the initial chirp $b^R(0)$. The parameter are $F=0.025$ and $\Omega_0=0$ for all plots.}
\end{figure}	
We consider the Hermitian limit of the two-level non-Hermitian system, whose momentum-space Hamiltonian is given by Eq. (\ref{SM-Hk}).
By setting $\Omega_0=0$, the system reduces to its Hermitian counterpart.
As in the non-Hermitian case, we consider the dynamics of a wave packet $\psi_R(t)=(\psi_1,\psi_2)^T$ under a weak linear potential $V(\bm{r},t)=-\bm{F}\cdot\bm{r}$. We adopt a four-step periodic driving protocol with period $T$, in which the potential $V(\bm{r},t)$ sequentially takes the values $F_0x$, $F_0y$, $-F_0x$, and $-F_0y$ over four consecutive intervals of equal duration $T/4$. With $\Omega=-1$, the initial wave packet is given by Eq. (\ref{SM-eqtrialR}).

Fig. \ref{SM-S2}(a) shows the wave packet trajectories in the Hermitian system over three driving periods. The trajectories remain nearly the same in each period. Fig. \ref{SM-S2}(b) shows the time evolution of the wave packet width, which remains nearly unchanged in the Hermitian system. Fig. \ref{SM-S2}(c) shows the time evolution of the wave packet chirp, with the inset illustrating its influence on the size of the real-space trajectory. The results show that although the chirp evolves with time in the Hermitian system, different initial chirp values have no effect on the real-space trajectories of the wave packets.

\section{Evolution of Extremely Broad and Narrow Wave Packets}
\begin{figure}[H]
	\centering
	\includegraphics[width=18cm,height=8.5cm]{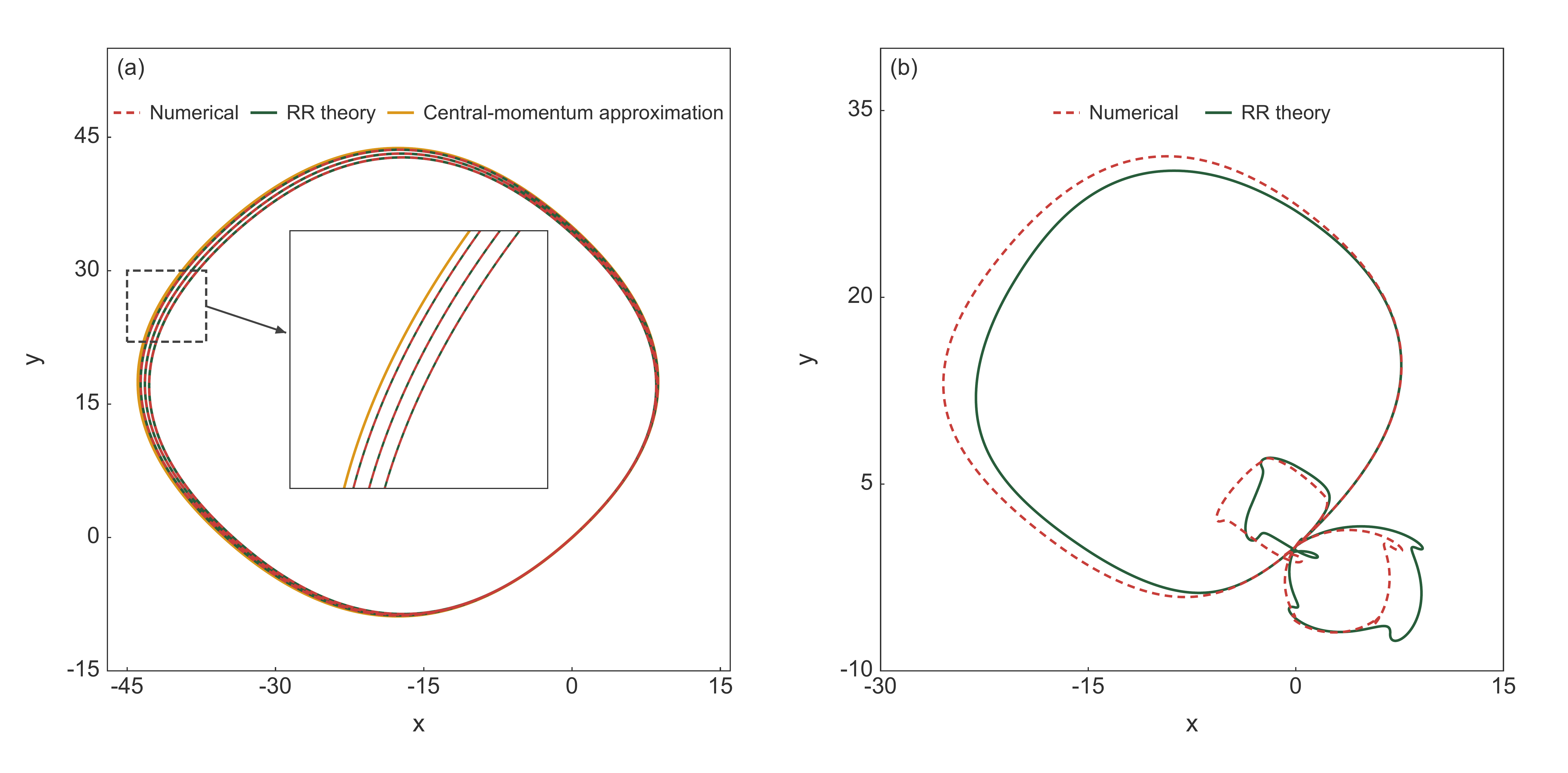}
	\caption{\label{SM-S3}Comparison between numerical and theoretical wave packet trajectories over three driving periods for different initial wave packet widths: (a) $w^R(0)=0.01$ and (b) $w^R(0)=0.1$. Both panels show results obtained using the right-state expectation value under a weak external force $F_0=0.025$, with the parameter $\Omega_0=1$.}
\end{figure}
To investigate the applicability of different theoretical approaches to extremely broad and narrow wave packets, we consider two representative cases at $\Omega_0=1$: a broad wave packet ($w^R(0)=0.01$) and a narrow wave packet ($w^R(0)=0.1$). Figure~\ref{SM-S3}(a) shows the results for the broad wave packet, where both the full trajectory equations and the central-momentum approximation exhibit only small deviations from the numerical trajectory, indicating that both approaches are applicable in this regime. As shown in the inset, the deviations of the central-momentum approximation are slightly larger than those of the full trajectory equations. For the narrow wave packet, relatively large deviations between our theoretical predictions and the numerical trajectories are observed, as shown in Fig.~\ref{SM-S3}(b). These deviations arise primarily because wave packets that are initially too narrow in real space lose their Gaussian profiles during evolution, thereby invalidating the Gaussian ansatz used in our variational theory. These characters are similar to the conventional semiclassical wave-packet descriptions for Hermitian systems requiring spatially extended wave packets \cite{SM-Sundaram1999,SM-Xiao2010}.

\end{document}